\documentclass{lmcs} 


\usepackage{hyperref}

\usepackage{amssymb}           
\usepackage{dsfont}            
\usepackage[all]{xy}           
\SelectTips{cm}{}              
\usepackage{tikz-cd}           

\newcommand{\nat}{\mathds{N}}
\newcommand{\reals}{\mathds{R}}
\newcommand{\estar}{e^{\star}}
\def\Set{{\mathsf{Set}}}
\def\eps{\varepsilon}
\newcommand{\set}[1]{\{ #1\}}
\newcommand{\pair}[1]{\langle #1 \rangle}
\DeclareMathOperator{\head}{head}
\DeclareMathOperator{\tail}{tail}
\DeclareMathOperator{\val}{val}
\DeclareMathOperator{\nextt}{next}
\DeclareMathOperator{\z}{z}
\renewcommand{\phi}{\varphi}
\renewcommand{\o}{\circ}
\def\monoto{\rightarrowtail}

\tikzstyle{shiftarr}=[
  rounded corners,
  to path={--([#1]\tikztostart.center)
           -- ([#1]\tikztotarget.center) \tikztonodes
           -- (\tikztotarget)},
]

\theoremstyle{plain} 

\begin{document}

\title[Nested Radicals and Corecursive Algebras]{Nested Radicals and Corecursive Algebras}


\author[V.~Noquez]{Victoria Noquez}[a]
\author[L.~Moss]{Lawrence S.~Moss}[b]

\address{Saint Mary's College of California, 1928 St Marys Rd, Moraga, CA 94575}	
\email{vln1@stmarys-ca.edu}  

\address{Indiana University Bloomington, Rawles Hall, 831 East 3rd St., Bloomington, IN 47405-7106}	
\email{lmoss@iu.edu}  





\begin{abstract}
  \noindent This paper continues work relating topics in continuous mathematics to topics in theoretical computer science.
We are especially interested in connecting infinitely nested radical expressions, as in Ramanujan's celebrated identity, to
the notion of a corecursive algebra for several basic set functors. 
The goal of the work is to see whether various 
nested radical expressions can be evaluated using corecursive algebras, or if new tools are needed. 
The basic idea is that a given expression canonically gives rise to a coalgebra on countably many variables
and an algebra for a set functor.  If that algebra  is corecursive, then the solution of the system in it is usually the value of the 
expression.  If it is not, then that is when new tools are needed. 
 We find that 
in a few simple cases, corecursive algebras can indeed be used to evaluate nested radical expressions. 
However, in general they are not sufficient.  This is
the situation with Ramanujan's expression, for example.  We show how an infinite nested expression gives rise to 
an \emph{approximating corecursive algebra} and to an \emph{enate} map.  If the given nested expression has a 
sensible interpretation, we argue that the enate map provides a sequence whose limit will coincide with the smallest
such interpretation, and it is equal to the intended value under hypotheses which we mention.
\end{abstract}

\maketitle


\section{Introduction}

The basic problem in this paper is to understand infinite nested roots such as 
 Ramanujan's famous 1911 identity: 
\begin{equation}\label{Ramanujan}  \sqrt{1+ 2\sqrt{1+3\sqrt{1+4\sqrt{1+\cdots}}}} = 3
\end{equation}
and to do so in a way that is connected with the ``coalgebraic approach'' to a set of problems having to do with
infinite processes of various sorts, especially ones originating in areas of theoretical computer science.
To spell out what we mean in more detail, it is useful to review work which we had done 
in~\cite{mossnoquez2022corecursive}
on \emph{continued fractions}.  A continued fraction expression is an expression 
such as 
\begin{equation}\label{continuedfraction}
       a_0 + \frac{1}{\displaystyle 1+ a_1+\frac{\rule{0pt}{10pt}1}{1+ a_2 + \displaystyle\frac{\rule{0pt}{10pt}1}{\cdots}}}.
      \end{equation}
 The $a_i$ are natural numbers (possibly $0$); there are other expressions which do not include the occurrences of ``+1''   
 and instead ask that all $a_i > 0$ for $i> 0$.
 We say ``continued fraction expression'' here, and this is no accident.    
 The theory of continued fractions is so well-developed that we sometimes forget that expressions like (\ref{continuedfraction}) 
do not come with a clear meaning.   The standard approach 
is naturally understood as a \emph{limit of finite approximations}.
One takes the meaning of (\ref{continuedfraction}) to simply be a limit of a sequence canonically 
determined by the expression (\ref{continuedfraction}).
We might call this the \emph{bottom-up} approach to the meaning of continued fraction expressions.
But this is not the only possible way to do things.  The \emph{top-down} approach is different.
We take (\ref{continuedfraction}) and associate an \emph{infinite system of equations}:
\begin{equation}
\label{eq-continued-fraction}
\begin{array}{lcl}
x_0  & = & a_0 + \frac{1}{1 + x_1} \\
x_1 & = & a_1 +  \frac{1}{1 + x_2} \\
  & \vdots & \\
x_n & = & a_{n} +  \frac{1}{1 + x_{n+1}} \\  
  & \vdots & \\
\end{array}
\end{equation}
The standard form of a continued fraction may be obtained from this by setting $y_n = 1 + x_n$, which gives $y_n = (1+a_n) + 1/y_{n+1}$.

Then we look for some structure, and some general principle about that structure which states that 
\emph{every system of equations like those in (\ref{eq-continued-fraction}) has a unique solution}.
Finally, we take the meaning of (\ref{continuedfraction}) to be the solution for $x_0$.

In the case at hand, there are two natural structures to look at.  First $(\reals_{\geq 0}, f)$, where 
$\reals_{\geq 0}$ is the set of non-negative reals, and $f\colon \nat\times\reals_{\geq 0} \to \reals_{\geq 0}$
is $f(n,r) = n + \frac{1}{1+ r}$.  The system (\ref{eq-continued-fraction}) may be recast as a function 
$e\colon X \to \nat\times X$, where $X$ is our set of variables $\set{x_0, x_1, \ldots}$.  Indeed, 
every system of equations like  (\ref{eq-continued-fraction}) has a unique solution in $(\reals_{\geq 0}, f)$.
This leads to the notion of a \emph{corecursive algebra}, and we will meet it in full detail soon.
But for now let us also mention a slightly different corecursive algebra which would also do what we want.
Let $\mathbb{A}$ be the set of positive irrational numbers, and let 
$f\colon \nat\times\mathbb{A} \to \mathbb{A}$ be given by the same formula: $f(n,r) = n + \frac{1}{1+ r}$.
Then we would have another corecursive algebra, $(\mathbb{A}, f)$.

\paragraph{Why bother with the top-down approach?} 
At this point one might wonder whether there is any difference between the top-down and bottom-up approaches, and
whether there is any advantage to the top-down approach.  To some extent, this is partly a matter of taste and experience.
Our feeling is that a set of concepts with names like \emph{corecursion}, \emph{coinduction}, and \emph{bisimulation}
have shown their value in areas of theoretical computer science where they originated.  So we feel that there ought to 
be classical results that are proved more easily and clearly using these ``co'' tools than with the bottom-up approach.
However, we do not at this time have a clear case.  So this paper is an exploration of ideas which we think could someday 
be useful to people investigating matters like continued fractions or iterated roots.  We aim to provide another set of 
tools for the toolbox in this area.

Let us return to discuss Ramanujan's expression in (\ref{Ramanujan}).
This, too, is an expression which calls out for an interpretation.  It is not entirely clear how to interpret it.
If it's a limit, what sequence are we taking the limit of?  Could it be that this expression could be 
parsed in several ways so as to obtain different limits?  (For comparison, recall 
the \emph{Riemann Series Theorem}: an infinite series like the
alternating harmonic series may be re-ordered to sum to an arbitrary real number.)
It is thus natural to ask the following question: can we obtain Ramanujan's famous 1911 identity
concerning (\ref{Ramanujan}) via a similar approach?

In order to set this up, we would consider the functor $FX= \mathbb{N}\times X$ on sets just as before.
And we would now consider
\begin{equation}
\label{eq-continued-fraction-as-system}
\begin{array}{lcl}
x_0  & = &   \sqrt{1 +2 x_1}\\
x_1 & = &   \sqrt{1 + 3 x_2} \\
  & \vdots & \\
x_n & = & \sqrt{1 + (n+2) x_{n+1}} \\  
  & \vdots & \\
\end{array}
\end{equation}
This leads to the question of whether every system of equations of this form has a unique solution in the reals
(or in some other structure).  If so, would it help with the understanding of iterated roots?

As is the case with continued fractions, we consider $f:\mathbb{N}\times\mathbb{R}_{\geq 0}\rightarrow\mathbb{R}_{\geq 0}$ defined by $f(n,r) = \sqrt{1 + (n+1)r}$ and $e:\mathbb{N}_{\geq 2}\rightarrow \mathbb{N}\times\mathbb{N}_{\geq 2}$ defined by $e(n) = (n-2,n+1)$. We will see later on how to use $e$ and $f$ to obtain the desired nested expression.

Any solutions to the system of equations in (\ref{eq-continued-fraction-as-system}) will have to satisfy $x_{n+1} = \frac{x_n^2-1}{n+2}$, and since $x_n\in \mathbb{R}_{\geq 0}$, we see that for every $n$, $x_n\geq 1$. So any solution to this system of equations does indeed yield an infinitely nested radical expression.

When $x_0=0$, there is no solution for $x_1$ in $\mathbb{R}_{\geq 0}$.  When $x_0=1$, $x_1$ must be $0$: there is no solution for $x_2$ in $\mathbb{R}_{\geq 0}$.  When $x_0 = 2$, $x_1 = \frac{3}{2}$, so $x_2 = \frac{5}{12}$, and thus, $x_3$ has no solution in $\mathbb{R}_{\geq 0}$.

However, as long as we choose $x_0\geq 3$, we will obtain a solution to the system of equations. And in fact, it is easy to verify that starting with $x_0 =3$ yields the expression we were hoping for.  But this is not the unique solution. 

\begin{prop}\label{motivatingprop} For $a\geq 3$, we have a 
solution to the system of equations in (\ref{eq-continued-fraction-as-system}): let 
$x_0 = a$,  and let $x_{n+1} = \frac{x_n^2 -1 }{n+2}$. \end{prop}

\begin{proof}
We check that $x_n\in \mathbb{R}_{\geq 0}$.
Indeed, we prove by induction that $x_n \geq 3+ n$. 
First, $x_0 =a\geq 3+0$.  Assume for some fixed $n$ that $x_{n} \geq 3+n$.  Then 
    \[ x_{n+1} = \frac{(x_n)^2 - 1}{n+2} \ge \frac{(n+3)^2-1}{n+2} = \frac{(n+3+1)(n+3-1)}{n+2} = \frac{(n+4)(n+2)}{n+2} = n+4 = (n+1)+3,\]
    as required.   In particular, $x_n \geq 0$ for all $n$.    
It follows that $x_{n} = \sqrt{ 1 + (n+2)x_{n+1}}$ for all $n$.  So $(x_n)$ is a solution to the system
in (\ref{eq-continued-fraction-as-system}).
\end{proof}

So in this case, despite its similarity to the continued fractions situation, this top-down approach does not provide us with a sensible way to capture the meaning of the infinitely nested radical expression. As we will see later on, it does however, provide a lower bound on possible solutions. That lower bound is our intended solution.

The main contribution of this paper is to reconcile the bottom-up and top-down approaches via a notion of \emph{approximating corecursive algebras}.  
The big idea is to start with an algebra, like the function $f(n,r) = \sqrt{1+(n+1)r}$ defined above, and define a corecursive algebra which outputs sequences whose limits yield the desired solutions. 
(We define algebras and coalgebras in Section~\ref{background}.)
We are in some way rephrasing the problem as systems of equations involving sequences, and then looking at the limits of those sequences to get information we need.  The framework is set up as a generalization of the corecursive algebra approach (like the one used for continued fractions) in the sense that, if we start with a corecursive algebra (that is, if our initial system of equations has a unique solution) then the resulting framework built around the approximating corecursive algebra will in fact coincide with that solution.  

In Section \ref{background}, we provide the required background about final coalgebras, coinduction, stream bisimulations, and corecursive algebras.  In Section \ref{ACA}, we define the notion of an approximating corecursive algebra and describe the conditions under which we obtain equality, like that which we desire to recover the Ramanujan identity above.  In Section \ref{ramanujan}, we apply our results to the Ramanujan identity and some generalizations, and in Section \ref{rootsofquadratics}, we apply the same machinery to express roots of quadratics as infinitely nested radical expressions.  In Section \ref{precisecorecursivealgebra} we explore an example where the desired infinitely nested radical is in fact obtained via a corecursive algebra, and does not require an approximating corecursive algebra. However, we will see that the approximating corecursive algebra will be useful in understanding some infinitely nested expressions as limits.  In Section \ref{whycorecursivealgebras}, we discuss the use of corecursive algebras instead of final coalgebras, and in Section \ref{infiniteexpressions}, we provide a more general discussion of the types of questions which our approach may apply to.

\section{Background}\label{background}

This paper brings the tools from the area of \emph{coalgebra} as studied in contemporary theoretical computer science to bear
on discussions of the meaning of infinitely nested terms, as in (\ref{Ramanujan}). 
This section contains background.

\subsection{Final Coalgebras, Coinduction, and Stream Bisimulations}

Let $\mathcal{C}$ be a category and $H\colon\mathcal{C}\to\mathcal{C}$ be a functor.
An \emph{$H$-coalgebra} is a pair $(C, f)$, where $f\colon C\to HC$.
We also speak of \emph{coalgebras for $H$}, and if the functor is fixed in a passage, we usually do not mention it.
If $(C,f)$ and $(B,g)$ are coalgebras, 
a \emph{morphism of coalgebras} $\alpha\colon B\to C$ is a morphism in $\mathcal{C}$ such that 
$H\alpha\o g = f\o \alpha$.  A coalgebra is \emph{final} if every coalgebra has a unique morphism into it.

In Section \ref{ACA}, we will be constructing a corecursive algebra whose carrier is the set of streams of non-negative real numbers.  As such, using stream bisimulations and coinduction will be a good way to prove the required equivalences of various streams.

\begin{exa}\label{finalcoalgebraexample} The main example in this paper concerns the category $\Set$ and the functor
$HX = \nat \times X$, where $\nat$ is the set of natural numbers.  More generally, we take any set $A$
and consider the functor $HX = A\times X$.  On  morphisms $f\colon X\to Y$, we define $Hf\colon HX\to HY$ by
$Hf(a, x) = (a, fx)$.
We also write $A$ for the constant functor with value $A$, and so we would write $A \times f$ for $Hf$.
A coalgebra for $H$ is then a set $X$ together with a map from $e\colon X\to A\times X$.
We usually write the components of this map as $\val\colon X\to A$, and $\nextt\colon X\to X$.

Here is a description of a final coalgebra for $H$ (see \cite{AMM25}, Example 2.5.4(3)).  
Consider the set $A^{\omega}$  of \emph{streams} over $A$;  these are just functions from the natural numbers to $A$.
They are the infinite sequences of elements of $A$.  
For a stream $a\in A^\omega$, $a=(a_0,a_1,\ldots)$, define $\head:A^\omega\rightarrow A$ and $\tail:A^\omega\rightarrow A^\omega$ to be $\head(a) = a_0$ and $\tail(a) = (a_1,a_2,\ldots)$. 
This gives an isomorphism $\pair{\head,\tail} \colon  A^{\omega} \to A\times A^{\omega}$.

We claim that this coalgebra $(A^\omega, \pair{\head,\tail})$ is final.   
Concretely, this means that for every coalgebra $\pair{\val,\nextt}\colon X \to A \times X$ there is a unique
$\pair{\val,\nextt}^*$ making the diagram below commute:
 \begin{equation}
 \label{finalstreams}
\xymatrix@C+2pc{X \ar[r]^-{\pair{\val,\nextt}} \ar[d]_-{\pair{\val,\nextt}^*} 
    &  A\times X  \ar[d]^-{A\times\pair{\val,\nextt}^*} \\ 
A^\omega \ar[r]_-{\pair{\head,\tail}} &     A \times A^{\omega}
   } 
 \end{equation}
This map $\pair{\val,\nextt}^*$ is
\begin{equation}\label{valnextstar}
\pair{\val,\nextt}^*(x) = (\val x, \val \nextt x, \val \nextt^2 x, \ldots,  \val \nextt^n x, \ldots)
\end{equation}
We say that $\pair{\val,\nextt}^*$ is defined by \emph{corecursion from $e= \pair{\val,\nextt}$}.
\end{exa}

\begin{rem}
 Sequences defined by corecursion are an important topic in this paper, and we must comment on some of our notation for them.
 In fact, we want to use several kinds of notation, depending on what we are proving.
 Given a coalgebra $\pair{\val,\nextt}\colon X \to A \times X$, and also some $x\in X$, 
 we might choose to be very concrete and give a formula for the $n$th term of $\pair{\val,\nextt}^*(x)$.  
 This would be 
 \begin{equation}\label{wouldbe}
(\pair{\val,\nextt}^*(x))_n = \val \nextt^n x,
 \end{equation}
and what we mean on the right is  $ \val (\nextt^n x)$.
On the other hand, we might also prefer to emphasize the commutativity of the square (\ref{finalstreams}).
This way, we would write 
 \begin{equation}\label{wouldwrite}
\begin{array}{lcl}
\head \pair{\val,\nextt}^*(x) & = & \val x \\
\tail \pair{\val,\nextt}^*(x) & = & \pair{\val,\nextt}^* (\nextt x)
\end{array}
\end{equation}
(To see this, follow an element $x$ from the upper-left of the square to the lower-right using both passages.)
Our point here is that we need both styles of notation and ideas in this paper,
(\ref{wouldbe}) and (\ref{wouldwrite}).
 \end{rem}

Just as induction is a tool for proving that maps out of an initial algebra are the same,
\emph{coinduction} is a tool for proving that maps \emph{into a final coalgebra} are the same.
Here is the relevant definition and result, specialized from the general setting of
final coalgebras to the case of streams.

\begin{defi}
A \emph{stream bisimulation} is a relation $R \subseteq A^{\omega} \times A^{\omega}$ such that
whenever $s\ R \ t$,
\begin{enumerate}
    \item $\head s = \head t$.
    \item $(\tail s)\  R\ (\tail t)$.
\end{enumerate}
Note that the second condition is \emph{not} $(\tail s)=  (\tail t)$.
\end{defi}

\begin{prop}\label{prop-stream-bisimulation}
 If $R$ is a stream bisimulation and $s\ R\ t$, then $s = t$.   
\end{prop}

\begin{proof}
The definition of a stream bisimulation tells us that we have a well-defined map as on the top below:
  \[
\xymatrix@C+2pc{R \ar[r]^-{\pair{p,q}} \ar[d]_-{\pair{p,q}^*} & 
A \times R  \ar[d]^-{A \times \pair{p,q}^*}\\
A^\omega \ar[r]_-{\pair{\head,\tail}} &     A \times A^{\omega}
   } 
\]
Here $p((s,t)) = \head s$ and $q((s,t )) = (\tail s, \tail t)$.   By the definition of a bisimulation, 
 $p((s,t)) = \head t$ as well, and also $q\colon R \to R$.
The principle of definition by corecursion gives us a unique map $\pair{p,q}^*\colon R\to A^{\omega}$ making the diagram commute. Explicitly, $\head\langle p,q\rangle^*(s,t) = \head s$ and $\tail\langle p,q\rangle^*(s,t) = \langle p,q\rangle^*(\tail s, \tail t)$. 
But the two projections $\pi_1\colon R\to A^{\omega}$ and $\pi_2\colon R\to A^{\omega}$ make it commute.
Thus $\pi_1 =\pair{p,q}^* = \pi_2$: they are the very same function.   Thus if $s\ R\ t$, we have $s = \pi_1((s,t)) =\pi_2((s,t)) = t$.
\end{proof}

This gives us a principle of \emph{proof by coinduction}:
To prove that two stream-valued maps, say $f, g\colon X \to A^{\omega}$ are equal, find a stream bisimulation $R$
such that for all $x\in X$, $(f x) R (g x)$.
The point here is that exhibiting a stream bisimulation gets us off the hook of doing an inductive proof.

\begin{rem}
Bisimulation was discovered in several areas in the 1970's and '80's. 
These areas include set theory, modal logic, and the general theory of automata and related systems.
The last area is closest to streams, and an early reference is Park~\cite{Park81}.
For streams specifically, and a treatment quite close to Proposition~\ref{prop-stream-bisimulation}
and our use of coinduction on streams, see Rutten~\cite{rutten}.
\end{rem}

\subsection{Corecursive Algebras}

We have seen final coalgebras in the previous section.   We now mention a generalization of this notion 
called \emph{corecursive algebras}.  It relies on the even more fundamental definition of an \emph{algebra for an endofunctor}.

\begin{defi}
Let $H\colon \mathcal{C}\to \mathcal{C}$ be an endofunctor on any category.
An \emph{algebra} is a morphism in $\mathcal{C}$ of the form $\alpha\colon HA \to A$.
(So it is dual to that of a coalgebra, where the morphism is of type $A\to HA$.)
We call $A$ the \emph{carrier} and $\alpha$ the \emph{structure map}.
We often write an algebra as $(A, \alpha)$, and sometimes we even abbreviate this to $A$, if the
structure is clear from the context.
A morphism of algebras $(A,\alpha)\to (B,\beta)$ is a morphism $\phi\colon A\to B$ in $\mathcal{C}$
such that $\phi \o \alpha = \beta \o H\phi$.  
\end{defi}

``Algebras'' in this sense come with no connection to vector spaces
(as in Hopf algebras)
or to monads (as in Eilenberg-Moore algebras).

The notion of a corecursive algebra
originates in Capretta~et al~\cite{cuv09}.

\begin{defi}
Let $H\colon \mathcal{C}\to \mathcal{C}$ be an endofunctor on any category.
An algebra $\alpha\colon HA \to A$ is \emph{corecursive} if for every
coalgebra $e\colon X\to HX$ there is a unique 
\emph{coalgebra-to-algebra
morphism $e^\dag\colon X \to A$}. This means that 
$e^\dag = \alpha\o He^\dag \o e$:
\[
\xymatrix@C+1pc{X \ar[r]^-{e} \ar[d]_-{e^\dag} 
    & HX \ar[d]^-{He^\dag}\\ 
   A  & \ar[l]^-{\alpha}   HA
   } 
 \]
The map $e^\dag$ is also called \emph{the solution of $e$
 in the algebra $(A,\alpha)$}.
\end{defi}

We call on a basic result on corecursive algebras related to fixed points.
In Section \ref{whycorecursivealgebras}, we discuss our use of corecursive algebras throughout this paper and their relationship to final coalgebras.

A \emph{fixed point} of an endofunctor $H:\mathcal{C}\to\mathcal{C}$ is an algebra $(A,\alpha)$ whose structure $\alpha$ is invertible.
We thus also have a coalgebra $(A,\alpha^{-1})$.

\begin{prop}\cite[Section 2]{cuv09}
\label{prop-invertible}
If a corecursive $H$-algebra $(A,\alpha)$ is a fixed point, 
then $(A,\alpha^{-1})$ is a final coalgebra. 
If $(A, \beta)$ is a final coalgebra, then  $(A,\beta^{-1})$ is a corecursive algebra.
\end{prop}

\begin{proof}
In the first assertion, a coalgebra-to-algebra morphism $e^\dag\colon (X,e)\to (A,\alpha)$
is the same as a coalgebra-to-coalgebra morphism $e^\dag\colon(X,e)\to (A,\alpha^{-1})$.
In the second assertion, we use a result known as Lambek's Lemma
(initial algebra structures are isomorphisms) in dual form. The unique coalgebra-to-coalgebra morphism is the same as the required coalgebra-to-algebra morphism.
\end{proof}

\section{Approximating Corecursive Algebras }\label{ACA}

In this section we will focus our attention on the functor $FX = \mathbb{N}\times X$ on sets.

We will describe a general method for taking an algebra $f:\mathbb{N}\times \mathbb{R}_{\geq 0}\rightarrow\mathbb{R}_{\geq 0}$ satisfying some conditions, and defining a corecursive algebra $\alpha:\mathbb{N}\times\mathbb{R}^\omega_{\geq 0}\rightarrow\mathbb{R}^\omega_{\geq 0}$
from it.  As the notation indicates, the carrier set of this algebra will be the streams of non-negative real numbers.
This corecursive algebra will have the following property: given a coalgebra $e:X\rightarrow\mathbb{N}\times X$,
and thus the coalgebra-to-algebra morphism  $e^\dag\colon X \to \mathbb{R}^\omega_{\geq 0}$,
for any coalgebra-to-algebra morphism $g$ from $e$ to $f$,
 $\lim e^\dag(x) \leq g(x)$ for all $x$. 
We call $(\mathbb{R}^\omega_{\geq 0},\alpha)$ the \emph{approximating corecursive algebra} for $f$.
Along the way, we will define an algebra $\beta:\mathbb{N}\times \overline{\mathbb{R}}_{\geq 0}\rightarrow\overline{\mathbb{R}}_{\geq 0}$ (the extended non-negative reals) whose restriction to $\mathbb{N}\times\mathbb{R}_{\geq 0}$ will coincide with $f$ such that $\beta$ is a weakly corecursive algebra (that is, for any coalgebra $e$, there will be at least one
coalgebra-to-algebra morphism from $e$ to $\beta$.  In fact, this will be the pointwise limit of $e^\dag$). 

The big idea is that we wish to recover infinitely nested expressions whose nesting can be viewed as repeated applications of some function. Ideally, we would be able to obtain that expression via a corecursive algebra and a judiciously chosen algebra.  We will see an example of this in Section \ref{precisecorecursivealgebra}.  However, as we will see in Sections \ref{ramanujan} and \ref{rootsofquadratics}, the algebra we need to obtain the desired expressions might not be corecursive.  So in order to work around this, we define $\alpha$ so that $e^\dag(x)$ gives a sequence whose entries approximate the expression which we would hope to obtain if $f$ were corecursive. 

As it turns out, when the original algebra is not corecursive, the limit of the sequence of approximations from $e^\dag$ only provides a lower bound for coalgebra-to-algebra morphisms from $e$ to $f$ (Theorem \ref{approximatecorecursivealgebra}).  We show that if we have a few additional assumptions on $f$ as well as the coalgebra $e$, we obtain equality: we show that the identity (actually, inclusion) map is a coalgebra-to-algebra morphism from $e$ to $f$ and use this to show that $x$ is equal to the limit of the sequence $e^\dag(x)$ (Theorem \ref{equalitytheorem}).

\subsection{Obtaining the Corecursive Algebra}\label{alphasection}

In this section, we will work a little more generally, as we wish to apply the result here to other functors later on in the paper.  

Let $F$ be a functor on $\Set$ of the form $FX = N\times X$ where $N$ is an arbitrary set.  Fix a pointed algebra $g:1+FY\rightarrow Y$, where $Y\neq \emptyset$.  Let $y_0\in Y$ denote the designated point (the image of $1 \to 1 + FY \to Y$).
Write $f$ for the composite $FY \to 1+FY \to Y$.

Define $\z:N\rightarrow Y$ by $\z(n) = f(n,y_0)$ and $\alpha:N\times Y^\omega\rightarrow Y^\omega$ and $\gamma:N\times Y^\omega\rightarrow Y^\omega$ by corecursion, giving their head and tail values.  The definition for $n\in N$ and $s\in Y^\omega$ is 
\begin{equation}\label{alphadef}
\begin{array}{lcl}
\head \alpha (n, s) & = & \z n \\
\tail \alpha(n,s) & = & \gamma(n,s)\\
\head \gamma (n, s) & = & f(n,\head s) \\
\tail \gamma(n,s) & = & \gamma(n,\tail s)\\
\end{array}
\end{equation}

\begin{thm}
\label{theorem-alpha-corecursive}
This algebra $\alpha$ is corecursive.
\end{thm}

Let $e:X\rightarrow N \times X$ be a coalgebra. 
We define a function $e^{\dag}$ just below, 
and in three steps we shall show that  $e^{\dag}$ is the unique coalgebra-to-algebra morphism.

As a preliminary,  
define $h\colon X\times\mathbb{N}\rightarrow Y$ by a recursion:
\begin{equation}\label{eq-k}
\begin{array}{lclcl}
h(x,0) & = & f(\val x, y_0) &= & \z (\val x)\\
h(x,n+1) & = & f(\val x, h(\nextt x, n))
\end{array}
\end{equation}
Now define the main function of interest $e^\dag:X\rightarrow Y^\omega$,
by \begin{equation}\label{edagdef} (e^\dag(x))_n = h(x,n).\end{equation}
Note that $e^\dag(x)$ is a sequence rather than a number, so we will use the notations $(e^\dag(x))_n$ and $e^\dag(x)(n)$ interchangeably as appropriate to denote the $n^{th}$ entry of the sequence, where indexing starts at $0$.
This leads to the following formulas:
\[
\begin{array}{lcl}
\head(e^\dag x) &  = & h(x,0) \\
\tail(e^\dag x) & = & n\mapsto (e^\dag x)(n+1)\\
 & & \mbox{also written $\lambda n. (e^\dag x)(n+1)$}
\end{array}
\]
And, in a more suggestive rendering we also sometimes write things out expansively:

\begin{equation}\label{concreteedag}(e^\dag(x))_{n} = f(\val x,f(\val(\nextt x),\ldots,f(\val(\nextt^{n}(x)),y_0))).\end{equation}

\begin{defi}\label{enatedef} For a coalgebra $e:X\rightarrow N\times X$, the \emph{enate\footnote{In linguistics, enate means having the same grammatical structure while containing semantically different elements. In genealogy, it means related through one's mother or female line (contrasted with agnate on the father's side).} map} of $e$ is this function $e^\dag:X\rightarrow Y^\omega$. \end{defi}

\begin{exa}
We return to our example related to Ramanujan's nested radical identity.
Here $N=\nat$, $Y = \reals_{\geq 0}$,
$g\colon 1 +\nat\times \reals_{\geq 0} \to \reals_{\geq 0}$ is given by $0$ in the first component
and $f(n,r) = \sqrt{1+(n+1)r}$.

Consider $X=\mathbb{N}_{\geq 2}$ and the coalgebra $e:\mathbb{N}_{\geq 2}\rightarrow\mathbb{N}\times\mathbb{N}_{\geq 2}$ given by $e(n) = (n-2,n+1)$. We have

\[
\begin{array}{lcl}
h(x, 0) & = & f(x-2,0) = \sqrt{1 + (x-1)0} = \sqrt{1}=1\\ \\
h(x,1) & =  & f(x-2, h(x+1, 0)) = f(x-2,f(x-1,0))\\
&=&\sqrt{1 + (x-1)\sqrt{1+(x)0}}= \sqrt{1 + (x-1)} \\ \\
h(x,2) & = & f(x-2, h(x+1,1)) = f(x-2,f(x-1,h(x+2,0))) = f(x-2,f(x-1,f(x,0)))\\
&=& \sqrt{1+(x-1)\sqrt{1+x\sqrt{1+(x+1)0}}}=\sqrt{1+(x-1)\sqrt{1+x}}\\ \\
h(x,3) &=& f(x-2,h(x+1,2)) = f(x-2,f(x-1,h(x+2,1)))  \\
&=& f(x-2,f(x-1,f(x,h(x+3,0)))) = f(x-2,f(x-1,f(x,f(x+1,0))))\\
&=& \sqrt{ 1 + (x-1)\sqrt{1 + x\sqrt{1 + (x+1)\sqrt{1 + (x+2)0}}}} \\
&=& \sqrt{ 1 + (x-1)\sqrt{ 1 + x\sqrt{ 1 + (x+1)}}}
\end{array}
\]
The specific case of $ x= 3$ is of interest in connection with (\ref{ramanujanidentity}).
We see that $e^{\dag}(3)$ is the sequence which starts with
\[
e^{\dag}(3) = 
(h(3,0), h(3,1), h(3,2), \ldots) = 
(1, \sqrt{1 + 2}, \sqrt{1 + 2\sqrt{1 + 3 }}, \sqrt{1 + 2\sqrt{1+3\sqrt{1+4}}},\ldots)
\]
\end{exa}

\begin{lem}\label{lemma-gamma}
For all $x\in X$, $ \tail e^\dag(x)  = \gamma(\val x,  e^\dag(\nextt x))$.
\end{lem}

\begin{proof}
We define a relation $R$ on streams by taking  
\begin{equation}\label{eq-R}
\lambda n. e^\dag(x)(n+j+1)  \ R \  \gamma(\val x, \lambda n. e^\dag(\nextt x)(n+j))
\end{equation}
for all $x\in X$ and $j\in \nat$.

We claim that $R$ is a stream bisimulation.
Let us check that related streams have the same head. Fix $x$ and $j$, and consider the pair in (\ref{eq-R}).
The head of
the stream on the left is the value at $0$:
\[ e^{\dag}(x)(j+1) = f(\val x, e^\dag(\nextt x)(j)).\]
On the right, 
\[\head(\gamma(\val x,\lambda n.e^\dag(\nextt x)(n+j))) = f(\val x, \head \lambda n.e^\dag(\nextt x)(n+j))\]\ 
Moreover, $\head \lambda n.e^\dag(\nextt x)(n+j)$
 is obtained by plugging $n =0$ into the body of the $\lambda$ expression, giving us $e^\dag(\nextt x)(j)$.  Thus, the head on the right is 
$f(\val x, e^\dag(\nextt x)(j))$.

Now let us check that two pairs related by $R$ have tails that are again related by $R$.
As above, we take the pair in (\ref{eq-R}) for some fixed $x$ and $j$.
The tail of the stream on the left is
$\lambda n. e^\dag(x)(n+j+2)$.
The tail of the stream on the right is
\[
\gamma(\val x, \tail \lambda n. e^\dag(\nextt x)(n+j)) = \gamma(\val x, \lambda n. e^\dag(\nextt x)(n+j+1))
.
\]
The pair of these two is related by $R$: we use the same $x$ and raise $j$ to $j+1$.

This concludes the proof that $R$ is a stream bisimulation.
Fix $x$ and take $j = 0$.  We have 
\[
\lambda n. e^\dag(x)(n+1)  \ R \  \gamma(\val x, \lambda n. e^\dag(\nextt x)(n)).
\]
On the left, we have $\tail e^\dag (x)$.  On the right, we have $\gamma(\val x, e^\dag(\nextt x))$.

We have checked that $R$ is a stream bisimulation, and this proves our result.
\end{proof}

\begin{lem}\label{lemma-e-dag-1}
The enate map $e^\dag$ is a coalgebra-to-algebra morphism:
for all $x$, $e^\dag( x) = \alpha(\val x, e^\dag \nextt x)$.
\end{lem}

\begin{proof}
The two streams $e^\dag x$ and $\alpha(\val x,e^\dag\nextt x)$  have the same head and tail, since
 \[ 
\begin{array}{lclcl}
\head e^\dag x & = & h(x, 0) & = & \z \val x\\
\head  \alpha(\val x, e^\dag \nextt x) & = &  \z \val x\\
\end{array}
 \]
and 
\[
\begin{array}{lcll}
\tail e^\dag x & = &  \gamma(\val x, e^\dag \nextt x) & \mbox{by Lemma~\ref{lemma-gamma}}\\
& = & \tail  \alpha(\val x, e^\dag \nextt x)& \mbox{by definition of $\alpha$}\\
\end{array}
 \]
\end{proof}

\begin{lem}\label{approxcorecalg}
The enate map $e^\dag$ is the unique coalgebra-to-algebra morphism.  Thus $\alpha$ is a corecursive algebra.
\end{lem}

\begin{proof}
Suppose $e^\ddag:X\rightarrow Y^\omega$ is a coalgebra-to-algebra morphism.  We need to check that for each $x$, $e^\ddag(x) = e^\dag(x)$. Let $S$ be 
the smallest set of pairs containing $\{(e^\dag(x),e^\ddag(x)):x\in X\}$ which is closed under the following: if $(a,b)\in S$, then for all $y\in X$, $(\gamma(\val y,a),\gamma(\val y,b))\in S$.  We will show that $S$ is a bisimulation of streams.

We argue by induction on $S$. First, fix $x\in X$.
Then \[\begin{array}{rcl}
\head e^\dag(x) &=& h(x,0)\\
&=& \z \val x\\
&=& \head (\alpha(\val x,e^\ddag(\nextt x)))\\
&=& \head e^\ddag(x)\\
\end{array}\]
Also,
$\tail e^\dag(x) =\tail \alpha(\val x,e^\dag(
\nextt x))
=\gamma(\val x,e^\dag(\nextt x))$ and similarly
for $e^{\ddag}$.
But $S$ contains the pair
\[
(\gamma(\val x,e^\dag(\nextt x)), \gamma(\val x,e^\ddag(\nextt x))),
\]
as desired.

For the induction step, take a pair  $(a,b)\in S$.  By induction hypothesis,
$\head a = \head b$, and $(\tail a, \tail b)\in S$.
Fix $y\in X$.  We have 
\[\begin{array}{rcl}
\head \gamma(\val y,a)&=& f(\val y,\head a)\\
&=& f(\val y,\head b)\\
&=& \head \gamma(\val y,b)\\
\end{array}\]
And finally, $\tail \gamma(\val y,a) = \gamma(\val y,\tail a)$ and $\tail\gamma(\val y,b) = \gamma(\val y,\tail b)$.
By the definition of $S$, these tails are related.
The induction is complete.
Hence, $S$ is a bisimulation of streams.  Thus, for all $x\in X$, $e^\ddag(x) = e^\dag(x)$, as required.
\end{proof}

Lemmas~\ref{lemma-e-dag-1} and~\ref{approxcorecalg} complete the proof of Theorem~\ref{theorem-alpha-corecursive}.

In the proof of Lemma~\ref{approxcorecalg}, specifically when proving $\head e^\dag x = \head e^\ddag x$, we see why our sequence from $\alpha$ begins with $f(n,y_0)$ and not $f(n,\head  s)$.  The point is that for an appropriate coalgebra-to-algebra morphism, we see inductively that each entry in the sequence does not depend on the morphism. 

\begin{defi} Let $F$ be a $\Set$ functor of the form $FX = N\times X$ where $N$ is a set and let $g:1+FY\rightarrow Y$ be a pointed $F$-algebra.  Let $f:FY\rightarrow 1+FY\rightarrow Y$ be the composite.  The \emph{approximating corecursive algebra} obtained from $f$ is $\alpha:N\times Y^\omega\rightarrow Y^\omega$ as in 
(\ref{alphadef}).
\end{defi}

\begin{rem}

Later on when $Y=\mathbb{R}_{\geq 0}$ and $y_0=0$, we will see that
for any coalgebra $e:X\rightarrow\mathbb{N}\times X$, the  entries of the enate map $e^\dag(x)$ are approximations of the expression we would expect to obtain from the unique coalgebra-to-algebra morphism from $e$ to $f$, if $f$ were a corecursive algebra. And indeed, in Corollary \ref{iffiscorec}, we see that if the original algebra is in fact corecursive, then the entries of $e^\dag$ approximate the solution of $e$ in $f$. This is where we reconcile the top-down and bottom up approaches to understanding infinitely nested expressions.  The solution of $e$ in the approximating corecursive algebra is the sequence whose limit is the infinitely nested expression, and in the case that the original algebra is corecursive, this in fact coincides with the top-down approach of finding the solution to a system of equations.\end{rem}

\begin{prop}\label{isomorphicACA} Let $F$ be a $\Set$ functor of the form $FX=N\times X$ where $N$ is a set.  Suppose $a:1+FY\rightarrow Y$ and $b:1+FZ\rightarrow Z$ are pointed $F$-algebras, and let $\alpha:N\times Y^\omega\rightarrow Y^\omega$ and $\beta:N\times Z^\omega\rightarrow Z^\omega$ be their corresponding approximating corecursive algebras. If $h:Y\rightarrow Z$ is a pointed $F$-algebra morphism, then $h^\omega:Y^\omega\rightarrow Z^\omega$ is an $F$-algebra morphism from $\alpha$ to $\beta$. Furthermore, if $h$ is a pointed $F$-algebra isomorphism, then $h^\omega$ is an $F$-algebra isomorphism.   
\end{prop}

\begin{proof}  

Let $y_0$ and $z_0$ be the designated points in $Y$ and $Z$ respectively. 

We need to check that the following diagram commutes: 

\[
\xymatrix@C+1pc{ N\times Y^\omega \ar[r]^-{\alpha} \ar[d]_-{N\times h^\omega} 
    &  Y^\omega \ar[d]^-{h^\omega}\\ 
N\times Z^\omega  \ar[r]_-{\beta} &     Z^\omega   \\
   } 
 \]

 We will define $\alpha$ and $\gamma$ as in Equation (\ref{alphadef}) and $\beta$ and $\delta$ analogously.   That is, 

 \begin{equation}
     \begin{array}{rcl}
        \head \alpha(n,s)&=& a(n,y_0)\\
        \tail \alpha(n,s) &=& \gamma(n,s)\\
        \head \gamma(n,s)&=& a(n,\head s)\\
        \tail \gamma(n,s) &=& \gamma(n,\tail s)\\
     \end{array}
     \qquad\qquad
     \begin{array}{rcl}
        \head \beta(n,s) &=& b(n,z_0)\\
        \tail \beta(n,s) &=& \delta(n,s)\\
        \head\delta(n,s) &=& b(n,\head s)\\
        \tail \delta(n,s) &=& \delta(n,\tail s)\\
     \end{array}
 \end{equation}

Since $h$ is a pointed $F$-algebra morphism, we know that $b\circ Fh = h\circ a$ and that $h(y_0) = z_0$. So in particular, for $n\in N$, $h(a(n,y_0)) = b\circ (N\times h)(n,y_0) = b(n,h(y_0))= b(n,z_0)$.  

Define $R$ as follows: for  $(n,s)\in N\times Y^\omega$, $h^\omega \alpha(n,s)\ R \ \beta(n,h^\omega s)$ and $h^\omega \gamma(n,s) \ R\  \delta(n,h^\omega s)$.  We will show that $R$ is a bisimulation of streams.

First consider $h^\omega\alpha(n,s)$ and $\beta(n,h^\omega s)$.  

\[\begin{array}{rcl}
\head h^\omega\alpha(n,s) &=& h\head\alpha(n,s)\\
&=& h(a(n,y_0))\\
&=& b(n,z_0)\\
&=& \head \beta(n,h^\omega s)\\
\end{array}\]
Second, 
$\tail h^\omega\alpha(n,s) = h^\omega \tail \alpha(n,s) =  h^\omega \gamma(n,s)$ and $\tail \beta(n,h^\omega s) = \delta(n, h^\omega s)$.
These are related by $R$. 

Next, consider $h^\omega\gamma(n,s)$ and $\delta(n,h^\omega s)$.  

\[\begin{array}{rcl}
\head h^\omega\gamma(n,s) &=& h(\head \gamma(n,s))\\
&=& h(a(n,\head s))\\
&=& b(n,h(\head s))\\
&=& \head \delta (n,h^\omega s)\\
\end{array}\]
And
\[ 
\begin{array}{lclcl}
\tail h^\omega\gamma(n,s) & =  & h^\omega \tail\gamma(n,s)  & = & h^\omega \gamma(n,\tail s)\\
\tail \delta (n,h^\omega s) & =  & \delta(n,\tail h^\omega s) & =  & \delta(n,h^\omega \tail s)
\end{array}
\]
These are related by $R$, replacing $(n,s)$ with $(n,\tail s)$.
Hence, $R$ is a bisimulation of streams, so 
\[ \beta\circ N\times h^\omega = h^\omega \circ \alpha,\]
as required.

 If $h$ is an isomorphism, then it has an inverse $h^{-1}$, and $(h^{-1})^\omega$ is the inverse of $h^\omega$. 
This, too, is easy to check by coinduction.
\end{proof}

Until this point, we wrote things at this level of generality because in Section \ref{pisection} we will apply Theorem \ref{theorem-alpha-corecursive} and Proposition \ref{isomorphicACA}  to a different functor.

However, for the remainder of this section, as well as in Section \ref{ramanujan} and Section \ref{rootsofquadratics}, we will focus our attention on the functor $F = \mathbb{N}\times X$ and take algebras $f$ of the form $f:\mathbb{N}\times\mathbb{R}_{\geq 0}\rightarrow\mathbb{R}_{\geq 0}$ with designated point $0$,  where we additionally assume that for a fixed $n\in\mathbb{N}$, $f(n,-):\mathbb{R}_{\geq 0}\rightarrow\mathbb{R}_{\geq 0}$ is continuous, non-decreasing, and unbounded.

\begin{exa} 
Again, towards recovering the Ramanujan identity, we let $f:\mathbb{N}\times \mathbb{R}_{\geq 0}\rightarrow \mathbb{R}_{\geq 0}$ be $f(n,r) = \sqrt{1+(n+1)r}$ and let $0$ be its designated point.  We note that for a fixed $n\in\mathbb{N}$, $f(n,-):\mathbb{R}_{\geq 0}\rightarrow\mathbb{R}_{\geq 0}$ is continuous, non-decreasing, and unbounded.  
\end{exa}

\subsection{The limit map $l$}

Let $\overline{\mathbb{R}}_{\geq 0}$ denote the extended non-negative reals, that is $\mathbb{R}_{\geq 0}\cup\{\infty\}$.  

Now define the algebra 
$\beta:\mathbb{N}\times \overline{\mathbb{R}}_{\geq 0}\rightarrow\overline{\mathbb{R}}_{\geq 0}$ by 
\begin{equation}\label{betadef}\beta(n,r) = \left\{
\begin{array}{ll}

f(n,r)   & \mbox{if } r\in\mathbb{R}_{\geq 0}\\
\infty & \mbox{if } r=\infty
\end{array}
\right.
\end{equation}

The point is that $\beta$ restricted to $\mathbb{N}\times\mathbb{R}_{\geq 0}$ is the same as $f$. 

Define $l:\mathbb{R}^\omega_{\geq 0}\rightarrow \overline{\mathbb{R}}_{\geq 0}$ by

\begin{equation}\label{ldef} l((a_i)) = \displaystyle{\limsup_{i\rightarrow\infty}}\, a_i \end{equation}

In most of our applications, we are dealing with non-decreasing sequences, so we will be able to use the limit and $\limsup$ interchangeably.  However, to obtain Lemma \ref{limsuplemma}, we will need $\limsup$ in case our input sequence from $\mathbb{R}^\omega_{\geq 0}$ does not converge but does not approach $\infty$ either.

    In this section, we have for the most part been avoiding working with individual entries of the sequences, and instead we have been using coinduction to prove equality of streams. However, in Lemma \ref{limsuplemma}, it will be more convenient to know the entries of these sequences in order to find the limit (or $\limsup$ as the case may be). 
    Thus, we need the following explicit definition of $\alpha$.

In this lemma and in later work, when we have a stream $s$, we often write 
\[
s=(s_0,s_1,\ldots).
\]

\begin{lem}\label{explicitalpha}For $(n,s)\in \nat\times Y^\omega$,
\[\begin{array}{lcll}
(\alpha(n,s))_0  &=  & f(n,y_0)\\
(\alpha(n,s))_k & = & f(n,s_{k-1}) & \mbox{ for $k\geq 1$}\\
\end{array}
\]
\end{lem}

\begin{proof} First let $(n,s)\in \mathbb{N}\times Y^\omega$.
    $$(\alpha(n,s))_0 = \head(\alpha(n,s)) = \z(n) = f(n,y_0)$$ and 
    $$(\gamma(n,s))_0 = \head (\gamma(n,s)) = f(n,\head (s)) = f(n,s_0).$$ 

We show by induction on $k$ that for all $(n,s)\in N\times Y^\omega$,  $(\alpha(n,s))_k = f(n,s_{k-1})$ and $(\gamma(n,s))_k = f(n,s_k)$. 
For $k = 1$, we have 
\[ 
\begin{array}{lclclclcl}
(\alpha(n,s))_1 & = & \head\tail \alpha(n,s)  & = & \head \gamma(n,s)  & = & f(n,\head s)  & = &f(n,s_0),\\
(\gamma(n,s))_1  & = & \head\tail \gamma(n,s)  & = & \head \gamma(n,\tail s)  & = & f(n,\head\tail s)  & = & f(n,s_1).
\end{array}
\]
We turn to the induction step.
Assume for some fixed $k\geq 1$, that for all $(n,s)\in N\times Y^\omega$,  $(\alpha(n,s))_k = f(n,s_{k-1})$ and $(\gamma(n,s))_k = f(n,s_k)$.  Then for any $(n,s)\in N\times Y^\omega$,
\[
(\alpha(n,s))_{k+1} =  (\tail(\alpha(n,s)))_k
= (\gamma(n,s))_k= f(n,s_k)\] 
and
\[
 (\gamma(n,s))_{k+1} = (\tail(\gamma(n,s)))_k=(\gamma(n,\tail(s)))_k = f(n,s_{k+1})
\]
\end{proof}

\begin{lem}\label{limsuplemma}  $l:\mathbb{R}^\omega_{\geq 0}\rightarrow\overline{\mathbb{R}}_{\geq 0}$ is an algebra
morphism from $\alpha$ to $\beta$.
That is, the following commutes: 

\[\begin{tikzcd}
    \mathbb{N}\times \mathbb{R}^\omega_{\geq 0} \ar{r}{\alpha} \ar{d}[swap]{\mathbb{N}\times l}& \mathbb{R}^\omega_{\geq 0} \ar{d}{l}\\
    \mathbb{N}\times \overline{\mathbb{R}}_{\geq 0} \ar{r}[swap]{\beta}& \overline{\mathbb{R}}_{\geq 0}
\end{tikzcd}\]
\end{lem}
\begin{proof}

Let $(n,s) \in \mathbb{N}\times \mathbb{R}^\omega_{\geq 0}$, where $s=(s_0,s_1,s_2,\ldots)$.

Suppose $\displaystyle{\limsup_{i\rightarrow\infty}}\ s_i =\infty$.  Then since $f$ is non-decreasing and unbounded in the second variable, $\displaystyle{\limsup_{i\rightarrow\infty}}\ f(n,s_i) = \infty$.  Thus, $l\circ\alpha(n,s) = \displaystyle{\limsup_{i\rightarrow\infty}}\ f(n,s_i) = \infty$ and $\beta\circ(\mathbb{N}\times l)(n,s) = \beta (n,\infty) = \infty$. 

Now suppose $\displaystyle{\limsup_{i\rightarrow\infty}}\ s_i\in\mathbb{R}_{\geq 0}$.

Fix $i$.  
We know that $f(n,s_j) \leq f(n,\displaystyle{\sup_{j\geq i}}\ s_j)$ for all $j\geq i$ since $f$ is non-decreasing, so $\displaystyle{\sup_{j\geq i}}\ f(n,s_j)\leq f(n,\displaystyle{\sup_{j\geq i}} s_j)$.  

For the other inequality, let $\varepsilon>0$ be given.  Since $f$ is continuous in the second variable, we can choose $\delta>0$ such that, for $r\in \mathbb{R}_{\geq 0}$, $$|\displaystyle{\sup_{j\geq i}}\ s_j-r|<\delta\Rightarrow|f(n,\displaystyle{\sup_{j\geq i}}\ s_j)-f(n,r)|<\varepsilon.$$  Choose $m\geq i$ such that $|\displaystyle{\sup_{j\geq i}}\ s_j - s_m|<\delta$.  Then $|f(n,\displaystyle{\sup_{j\geq i}}\ s_j) - f(n,s_m)|<\varepsilon$.  This means that 
\[f(n,\displaystyle{\sup_{j\geq i}}\ s_j) \leq f(n,s_m) + \varepsilon\leq \displaystyle{\sup_{j\geq i}}\ f(n,s_j) + \varepsilon.\]  This, for all $\varepsilon> 0$, tells us  that  $f(n,\displaystyle{\sup_{j\geq i}}\ s_j) \leq \displaystyle{\sup_{j\geq i}}\ f(n,s_j)$.  
Hence, 
\[ \displaystyle{\sup_{j\geq i}}\ f(n,s_j)= f(n,\displaystyle{\sup_{j\geq i}}\ s_j).\]
Thus, since $f$ is continuous in the second variable, 

\[\begin{array}{rcl}
\displaystyle{\limsup_{i\rightarrow\infty}} f(n,s_i) &=& \displaystyle{\lim_{i\rightarrow\infty}} \displaystyle{\sup_{j\geq i}}\ f(n,s_j)\\
&=& \displaystyle{\lim_{i\rightarrow\infty}} f(n,\displaystyle{\sup_{j\geq i}}\ s_j)\\
&=& f(n,\displaystyle{\lim_{i\rightarrow\infty}}\displaystyle{\sup_{j\geq i}}\ s_j)\\
&=& f(n,\displaystyle{\limsup_{i\rightarrow\infty}}\ s_i)\\
\end{array}\]

Since $\displaystyle{\limsup_{i\rightarrow\infty}}\ s_i\in\mathbb{R}_{\geq 0}$, $\beta(n,\displaystyle{\limsup_{i\rightarrow\infty}}\ s_i)=f(n,\displaystyle{\limsup_{i\rightarrow\infty}}\ s_i)$, so
by Lemma \ref{explicitalpha},
\[\begin{array}{rcl}
l\circ\alpha(n,s) &=& l((f(n,0),f(n,s_0),f(n,s_1),\ldots))\\
&=& \displaystyle{\limsup_{i\rightarrow\infty}}\ f(n,s_i)\\
&=& f(n,\displaystyle{\limsup_{i\rightarrow\infty}}\ s_i)\\
&=& \beta(n,\displaystyle{\limsup_{i\rightarrow\infty}}\ s_i)\\
&=& \beta\circ(\mathbb{N}\times l)(n,s)\\
\end{array}\]

 This completes the proof.
\end{proof}

And now we can show that $\beta$, whose restriction is our original algebra $f$, is a weakly corecursive algebra. 

\begin{cor} 
\label{cor-weakly-corecursive}
$\beta:\mathbb{N}\times\overline{\mathbb{R}}_{\geq 0}\rightarrow \overline{\mathbb{R}}_{\geq 0}$ is a weakly corecursive algebra.
In more detail, for every coalgebra  $e\colon X\rightarrow \mathbb{N}\times X$, the map $l\o e^\dag$ below is a
coalgebra-to-algebra map:
\[
      \begin{tikzcd}
        X \ar{d}[swap]{e^\dag} \ar{r}{e} 
      & 
        \mathbb{N}\times X \ar{d}{\mathbb{N}\times e^\dag} 
       \\
        \mathbb{R}^\omega_{\geq 0} 
        \ar{d}[swap]{l}
        &
      \mathbb{N}\times\mathbb{R}^\omega_{\geq 0}  \ar{d}{\mathbb{N}\times l} \ar{l}{\alpha}
        \\
\overline{\mathbb{R}}_{\geq 0} 
        & 
        \mathbb{N}\times\overline{\mathbb{R}}_{\geq 0} \ar{l}{\beta}
      \end{tikzcd}
\]
\end{cor}

In particular, as we will see later on, $l\circ e^\dag$ is the canonical coalgebra-to-algebra morphism from $e$ to $\beta$, in the sense that 
$l\circ e^\dag$ will be used to provide a lower bound for any coalgebra-to-algebra morphism from $e$ to $f$ (when such a morphism exists).

\begin{lem}\label{finite-solution} 
If $l\o e^{\dag}$ factors as $\iota\o e^\star$, where $\iota\colon \mathbb{R}_{\geq 0} \to \overline{\mathbb{R}}_{\geq 0}$
is the inclusion and $\estar\colon X \to \mathbb{R}_{\geq 0}$, then $\estar$ is a solution to $e$ in $f$.
\end{lem}

\begin{proof}
Consider the following diagram:
\[
      \begin{tikzcd}
        X \ar{d}[swap]{\estar} \ar{r}{e}  \arrow[shiftarr={xshift=-60pt},swap,"l \o e^\dag"]{dd} 
      & 
        \mathbb{N}\times X \ar{d}{\mathbb{N}\times \estar} \arrow[shiftarr={xshift=60pt},"\nat\times(l \o e^\dag)"]{dd} 
       \\
        \mathbb{R}_{\geq 0}
        \ar{d}[swap]{\iota}
        &
      \mathbb{N}\times\mathbb{R}_{\geq 0}  \ar{d}{\mathbb{N}\times \iota} \ar{l}{f}
        \\
\overline{\mathbb{R}}_{\geq 0} 
        & 
        \mathbb{N}\times\overline{\mathbb{R}}_{\geq 0} \ar{l}{\beta}
      \end{tikzcd}
\]
We show that $\estar = f \o (\nat\times \estar)\o e$. 
Since $\iota$ is monic, we need only show that these two morphisms are equal when post-composed with $\iota$.
This is a routine diagram chase, using Corollary \ref{cor-weakly-corecursive} and the fact that the restriction of $\beta$ to $\mathbb{R}_{\geq 0}$ coincides with $f$, so $\beta\circ (\mathbb{N}\times \iota) = \iota\circ f$.
\end{proof}

By Lemma~\ref{finite-solution}, whenever $l\o e^{\dag}$ takes only finite values, $e^\star$ is a solution to $e$ in $f$.
Now we turn our attention back to
the original algebra $f:\mathbb{N}\times \mathbb{R}_{\geq 0}\rightarrow \mathbb{R}_{\geq 0}$.  For a given coalgebra $e:X\rightarrow\mathbb{N}\times X$, a coalgebra-to-algebra morphism from $e$ to $f$ might not be unique.
It might not even exist. 
But if it does, by Lemma \ref{boundforg}, it is bounded below by the coalgebra-to-algebra morphism $e^\star$.

\begin{exa}\label{notCorecursive1}
As we saw in Proposition \ref{motivatingprop}, the system of equations defining the Ramanujan identity does not have a unique solution.  Here we rephrase that in terms of corecursive algebras. 

That is, we show that for the functor $FX = \nat \times X$, the algebra $\nat\times \reals_{\geq 0} \to  \reals_{\geq 0} $ given by
\[ f(n,r) = \sqrt{1+(n+1)r}\]  is not a corecursive algebra. 

Let $X = \nat_{\geq 2} = \set{2, 3, \ldots }$.  Let $e\colon X\to \nat\times X$ be 
 $e(n) = (n-2,n+1)$.
We exhibit many coalgebra-to-algebra morphisms from
$(X,e)$ to $(\reals_{\geq 0}, f)$.
For any $a \geq 2$,

 let 
\[
g_a(n) = \left\{
\begin{array}{ll}
a & \mbox{if $n = 2$}\\
\frac{(g_a(n-1))^2 -1}{n-2} & \mbox{if $n\geq 3$}
\end{array}
\right.
\]
An induction on $n$ shows that $g_a(n) \geq  n$ for all $n$. 
For $n = 2$, $g_a(n) = a \geq 2 = n$.
Assuming that $n \geq 2$ and  $g_a(n) \geq  n$,
\[ g_a(n+1) = \frac{(g_a(n))^2 -1}{n-1} \geq \frac{n^2 -1}{n-1} = n+ 1.
\]
The point is that $g_a(n) \in\reals_{\geq 0}$ for all $n$, provided $a \geq 2$.
We show that each choice of $a$ makes $g_a$ a coalgebra-to-algebra morphism. 
Here is the verification:

$f\circ (\mathbb{N}\times g_a)\circ e(2) =  f (0, g_a(3)) = \sqrt{1 + 1\cdot g_a(3)} = \sqrt{ 1+ \frac{(g_a(2))^2 -1}{2-1}} =g_a(2)$.

\smallskip\noindent
And for $n\geq 3$, 
\[ f\circ(\mathbb{N}\times g_a)\circ e(n) =f(n-2,g_a(n+1)) = \sqrt{ 1 + (n-1)\cdot \frac{(g_a(n))^2-1}{(n-1)}} = g_a(n).
\]
Thus, each choice of $a\geq 2$ gives a coalgebra-to-algebra morphism $g_a$.  It follows that $f$ is not corecursive.
\end{exa}

We will see however that the limit of the approximating corecursive algebra for this $f$ (that is, $e^\star$) will in fact coincide with the $a=2$ case here.  We will see that this provides a lower bound for coalgebra-to-algebra morphisms from $e$ to $f$.

We now turn back to an algebra $f:\mathbb{N}\times\mathbb{R}_{\geq 0}\rightarrow\mathbb{R}_{\geq 0}$ which is continuous, non-decreasing, and unbounded in the second variable, and a coalgebra $e:X\rightarrow\mathbb{N}\times X$. 

\begin{lem} \label{lemma-mon}
Let  $f\colon\mathbb{N}\times \mathbb{R}_{\geq 0}\rightarrow \mathbb{R}_{\geq 0}$ be monotone
in its second argument, and let 
$e^{\dag}\colon X\to \mathbb{R}^\omega_{\geq 0} $ be its enate map. 
Then for all $x$, $e^{\dag} x$ is a monotone sequence: $(e^\dag x)_n \leq (e^\dag x)_{n+1}$ for all $n$.
\end{lem}

\begin{proof} 
Recall the map $h\colon X\times \nat\to \mathbb{R}_{\geq 0}$ from (\ref{eq-k}).
We show by induction on $n$ that for all $x\in X$, $h(x, n) \leq h(x, n+1)$.
For $n = 0$, $h(x,0) = f(\val x, 0) \leq f(\val x, h(\nextt x, 0)) = h(x, 1)$.
Assuming our result for $n$, we have
\[
h(x, n+1) = f(\val x, h(\nextt x, n)) \leq f(\val x, h(\nextt x, n+1)) = h(x, n+2).
\]
We used the monotonicity assumption on $f$.  This concludes our induction.
And now we are done, since
$(e^{\dag}x)(n) = h(x,n) \leq h(x, n+1) = (e^{\dag} x)(n+1)$.
\end{proof}

\begin{lem}\label{boundforg} Let $e:X\rightarrow\mathbb{N}\times X$ be a coalgebra and let  $e^\dag\colon X\to \mathbb{R}^\omega_{\geq 0}$ be its enate map.  
Suppose
that $g:X\rightarrow \mathbb{R}_{\geq 0}$ is a coalgebra-to-algebra morphism from $e$ to $f$:  
\[\begin{tikzcd}
    X \ar{r}{e} \ar{d}[swap]{g} & \mathbb{N}\times X \ar{d}{\mathbb{N}\times g}\\
    \mathbb{R}_{\geq 0} & \mathbb{N}\times\mathbb{R}_{\geq 0} \ar{l}{f}
\end{tikzcd}\]
Then $l\circ e^\dag$
factors through $\mathbb{R}_{\geq 0}\to \overline{\mathbb{R}}_{\geq 0}$.
Hence we regard $l\o e^{\dag}$ as the map $e^\star\colon X\rightarrow\mathbb{R}_{\geq 0}$.
Moreover, $g(x) \geq e^\star x$.
\end{lem}

\begin{proof}
We first show that for all $x\in X$ and all $n$, $g x \geq (e^\dag x)_n$.   The proof is by induction on $n$.
For $n = 0$, 
\[
g x  = f(\val x, g(\nextt x)) 
\geq f(\val x, 0)
= (e^{\dag} x)_0.
\]
Assume our result for $n$ and for all $x$. Now fix $x$ and note that, by the induction hypothesis applied to $\nextt x$, $g(\nextt x) \geq (e^\dag \nextt x)_n$, so since $f(\val x,-)$ is non-decreasing, 
\[
g x = f(\val x, g(\nextt x)) 
\geq f(\val x, (e^\dag \nextt x)_n)
= (e^{\dag} x)_{n+1}.
\]
This shows that each sequence $e^\dag x$ is bounded above, and thus, factors through $\mathbb{R}_{\geq 0}$. By Lemma~\ref{lemma-mon},  $e^\dag x$ is monotone.   
Thus, each sequence $e^\dag x$ is convergent, and since $gx\geq (e^\dag x)_n$ for all $n$, $gx\geq \displaystyle{\lim_{n\rightarrow\infty}} (e^\dag x)_n = l\circ e^\dag x=e^\star x$, as required.

\end{proof}

\subsection{A Lower Bound via the Approximating  Corecursive Algebra}

Putting it all together, we get the following theorem.   The big idea is that $e^\dag$ creates a sequence of approximations of the output we would hope to obtain via a coalgebra-to-algebra morphism from $e$ to $f$, if $f$ were a corecursive algebra.  

\begin{thm}\label{approximatecorecursivealgebra}
Let $F$ be the functor $FX = \mathbb{N}\times X$ on sets.  Let $f:\mathbb{N}\times\mathbb{R}_{\geq 0}\rightarrow\mathbb{R}_{\geq 0}$ be an $F$-algebra such that for any fixed $n\in \mathbb{N}$, the function $f(n,-):\mathbb{R}_{\geq 0} \rightarrow\mathbb{R}_{\geq 0}$ is continuous, non-decreasing, and unbounded.  

Define $\alpha:\mathbb{N}\times\mathbb{R}_{\geq 0}^\omega\rightarrow\mathbb{R}^\omega_{\geq 0}$ as in (\ref{alphadef}) with $y_0=0$, 
$\beta:\mathbb{N}\times \overline{\mathbb{R}}_{\geq 0} \to \overline{\mathbb{R}}_{\geq 0}$ as in (\ref{betadef}),  and $l:\mathbb{R}_{\geq 0}^\omega\rightarrow\overline{\mathbb{R}}_{\geq 0}$ as in (\ref{ldef}).  Then

\begin{enumerate}
    \item $\alpha:\mathbb{N}\times\mathbb{R}^\omega_{\geq 0}\rightarrow\mathbb{R}^\omega_{\geq 0}$ is an $F$-corecursive algebra.  
    For each coalgebra $e\colon X \to \nat\times X$, its enate map  
 $e^\dag:X\rightarrow\mathbb{R}^\omega_{\geq 0}$ is the unique coalgebra-to-algebra morphism from $e$ to $\alpha$. 
    \item $l: \mathbb{R}^\omega_{\geq 0}\rightarrow \overline{\mathbb{R}}_{\geq 0}$ is an $F$-algebra to $F$-algebra morphism from $\alpha$ to $\beta$.
\item The following diagram commutes:

    \[
      \begin{tikzcd}
        X \ar{d}[swap]{e^\dag} \ar{r}{e} 
      & 
        \mathbb{N}\times X \ar{d}{\mathbb{N}\times e^\dag} 
       \\
        \mathbb{R}^\omega_{\geq 0} 
        \ar{d}[swap]{l}
        &
      \mathbb{N}\times\mathbb{R}^\omega_{\geq 0}  \ar{d}{\mathbb{N}\times l} \ar{l}{\alpha}
        \\
\overline{\mathbb{R}}_{\geq 0} 
        & 
        \mathbb{N}\times\overline{\mathbb{R}}_{\geq 0} \ar{l}{\beta}
      \end{tikzcd}
\]

Thus, $\beta:\mathbb{N}\times \overline{\mathbb{R}}_{\geq 0}\rightarrow\overline{\mathbb{R}}_{\geq 0}$ is a weakly corecursive algebra.

\item If $g:X\rightarrow \mathbb{R}_{\geq 0}$ is coalgebra-to-algebra morphism from $e$ to $f$ (that is, $g = f\circ (\mathbb{N}\times g)\circ e$), then  $l\circ e^\dag$
factors as $\iota\circ e^\star$ where  $e^\star:X\rightarrow \mathbb{R}_{\geq 0}$ and $\iota:\mathbb{R}_{\geq 0}\hookrightarrow \overline{\mathbb{R}}_{\geq 0}$ is the inclusion. 
Moreover, for all $x\in X$, $g(x) \geq e^\star x$.  In other words, if a solution of $e$ in $(\mathbb{R}_{\geq 0},f)$ exists, then  $\estar$ is a solution of $e$ in $(\mathbb{R}_{\geq 0},f)$, and in this sense, it is the least such by Lemmas~\ref{boundforg} and~\ref{finite-solution}.
    
\end{enumerate}
\end{thm}

Again, the whole idea here is that the enate map $e^\dag$ provides a sequence which approximates what we would expect to obtain if the original algebra had been corecursive.

\begin{cor}\label{iffiscorec}
   Suppose the original algebra $f:\mathbb{N}\times \mathbb{R}_{\geq 0}\rightarrow\mathbb{R}_{\geq 0}$ is a corecursive algebra.  Let $e:X\rightarrow\mathbb{N}\times X$ be a coalgebra and let $e^\ddag$ be the unique coalgebra-to-algebra morphism from $e$ to $f$. 
    Then for all $x$, $e^\ddag(x) = \estar(x)$.  That is, the sequence $e^{\dag}(x)$ converges to $e^\ddag(x)$.
\end{cor}

\begin{proof}
Since the coalgebra-to-algebra morphism $e^\ddag:X\rightarrow\mathbb{R}_{\geq 0}$ from $e$ to $f$ exists, by Theorem \ref{approximatecorecursivealgebra}(4),  $l\circ e^\dag$ factors through $\mathbb{R}_{\geq 0}$.  
By Lemma~\ref{finite-solution}, $\estar$ is a coalgebra-to-algebra morphism from $e$ to $f$, and hence, must be equal to $e^\ddag$. 
\end{proof}

\subsection{Equality via Additional Assumptions}

Towards our applications in Sections \ref{ramanujan} and \ref{rootsofquadratics}, if our coalgebra and algebra satisfy some additional conditions, we get the following useful equality. 

\begin{thm}\label{equalitytheorem}

Suppose $f:\mathbb{N}\times \mathbb{R}_{\geq 0}\rightarrow \mathbb{R}_{\geq 0}$ is an $F$-algebra such that for any fixed $n\in\mathbb{N}$, $f(n,-):\mathbb{R}_{\geq 0}\rightarrow\mathbb{R}_{\geq 0}$ is continuous, non-decreasing, and unbounded.  
    Suppose $e:X\rightarrow\mathbb{N}\times X$ is a coalgebra whose carrier $X$ is a subset of $\mathbb{R}_{\geq 0}$ and
    suppose  the algebra $f$ satisfies the following additional conditions: 
    
    \begin{enumerate}
    \item For all $x\in X$, $f(\val x,\nextt x) = x.$

    \item There exists a positive integer $m$ such that for all $c\in\mathbb{R}$ with $0<c<1$ and  $(n,r)\in\mathbb{N}\times\mathbb{R}_{\geq 0}$, 
    
    $$cf(n,r) \leq  f(n,c^mr),$$ 
    
    and for all $x\in X$, $f(\val \nextt^j x,0)\neq 0$ and 
    
\[ \displaystyle{\lim_{j\rightarrow\infty}} c^{m^j} \frac{f(\val \nextt^{j} x,\nextt^{j+1} x)}{f(\val\nextt^{j} x,0)} =0.\]

     \end{enumerate}

    Then for all $x\in X$, $e^\star(x) = x$.
\end{thm}

\begin{proof}
    First note that inclusion map $\iota:X\hookrightarrow\mathbb{R}_{\geq 0}$ satisfies the conditions of Theorem \ref{approximatecorecursivealgebra}(4) for $g:X\rightarrow \mathbb{R}_{\geq 0}$.  Indeed, for $x\in X$, $f\circ(\mathbb{N}\times \iota)\circ e(x) =f(\val x,\nextt x) = x = \iota(x)$. 
So we know  that $e^\star x=\lim e^\dag(x) \leq \iota(x) = x$.
    For the reverse inequality, we follow Herschfeld's technique in \cite{herschfeld}.

Define $p(x,0) = f(\val x,\nextt x)$ and $p(x,j+1) = f(\val x, p(\nextt x,j))$. 
We claim that $x=p(x,j)$ for all $j\in\mathbb{N}$. 
For $j = 0$,   $p(x,0)= f(\val x, \nextt x) = x$.
Fix $j\geq 0$ and assume that $x =p(x,j)$ for all $x\in X$.
Then 
\[ p(x,j+1) = f(\val x,p(\nextt x,j)) = f(\val x,\nextt x) = x.\]
Our claim is proved.  Expanding $p(x,j)$, we see that \begin{equation} x =f(\val x,f(\val \nextt x,f(\val \nextt^2 x,\ldots,f(\val \nextt^{j-1} x, f(\val \nextt^{j} x, \nextt^{j+1} x)))))\end{equation}
Recall, from Equation (\ref{concreteedag}) we have a similar expression
\[ (e^\dag(x))_{j} = f(\val x,f(\val \nextt x,f(\val \nextt^2 x,\ldots,f(\val \nextt^{j-1} x, f(\val \nextt^{j} x, 0)))))\]

Let $\varepsilon>0$ be given.  For $x=0$, $\lim e^\dag x \geq 0=x$, so we have the desired inequality.  Otherwise, let $c = 1-\frac{\varepsilon}{x}$.  By choosing $\varepsilon>0$ to be smaller if necessary, $0<c<1$, and $x-\varepsilon = cx$. 
And
    \[\begin{array}{rcl}
    x - \varepsilon &=& cx\\
    &=& cf(\val x,f(\val \nextt x,f(\val \nextt^2 x,\ldots,f(\val \nextt^{j-1} x, f(\val \nextt^{j} x, \nextt^{j+1} x)))))\\
    &\leq&f(\val x,c^mf(\val \nextt x,f(\val \nextt^2 x,\ldots,f(\val \nextt^{j-1} x, f(\val \nextt^{j} x, \nextt^{j+1} x)))))\\
    &\leq&f(\val x,f(\val \nextt x,c^{m^2}f(\val \nextt^2 x,\ldots,f(\val \nextt^{j-1} x, f(\val \nextt^{j} x, \nextt^{j+1} x)))))\\
    &\leq& \ldots \\
    &\leq& f(\val x,f(\val \nextt x,f(\val \nextt^2 x,\ldots,f(\val \nextt^{j-1} x, c^{m^j}f(\val \nextt^{j} x, \nextt^{j+1} x)))))\\
    \end{array}\]

  By assumption, $\displaystyle{\lim_{j\rightarrow\infty}} c^{m^j} \frac{f(\val \nextt^{j} x,\nextt^{j+1} x)}{f(\val\nextt^{j} x,0)} =0$.  Thus, by choosing $j$ to be sufficiently large, $c^{m^j} f(\val\nextt^{j} x,\nextt^{j+1} x) < f(\val\nextt^{j}x,0)$.  So since $f$ is non-decreasing in its second argument, this is 

  \[\begin{array}{rcl}
   & \leq & f(\val x,f(\val \nextt x,f(\val \nextt^2 x,\ldots,f(\val \nextt^{j-1} x, f(\val\nextt^{j} x,0)))))\\
   &=& (e^\dag(x))_{j}
  \end{array}\]

  Since $(e^\dag(x))_j$ is a non-decreasing sequence, $x-\varepsilon \leq \displaystyle{\lim_{j\rightarrow\infty}} (e^\dag(x))_j = l\circ e^\dag(x)=e^\star x$.

  This for all $\varepsilon>0$, gives us our result.
\end{proof}

\section{Ramanujan's infinite nested radical identity}\label{ramanujan}

We will use our results to recover a famous identity given by Ramanujan in 1911 \cite{berndt1989ramanujans}:
\begin{equation}
3 = \sqrt{ 1 + 2\sqrt{ 1+ 3 \sqrt{ 1 + 4\sqrt{\ldots}}}}
    \label{ramanujanidentity}
\end{equation}

 First, we need to be precise about what we mean when we write an infinitely nested radical with ellipses. As we saw in Proposition \ref{motivatingprop}, viewing this as the solution of the system of equations (\ref{eq-continued-fraction-as-system}) did not yield a unique solution.  
So we will need  to view this as the limit of a sequence.  Specifically, consider the sequence
 \[ \sqrt{1+2\sqrt{1+3\sqrt{1+\ldots \sqrt{1+(3+k)}}}}\]
with $k+2$ many radicals in the $k^{\mathrm{th}}$ entry.    Our task is to check that this sequence converges to $3$ as $k$ goes to infinity.

Let $f:\mathbb{N}\times\mathbb{R}_{\geq 0}\rightarrow\mathbb{R}_{\geq 0}$ be defined by $f(n,r) = \sqrt{1+(n+1)r}$.  
Our plan for recovering (\ref{ramanujanidentity}) is to look at
one particular coalgebra, namely  $e:\mathbb{N}_{\geq 2}\rightarrow\mathbb{N}\times\mathbb{N}_{\geq 2}$ by $e(n) = (n-2,n+1)$
and to study its enate map $e^{\dag}$.  
However, as we saw in Example \ref{notCorecursive1}, the algebra $f$ is not corecursive.

Now we can prove the Ramanujan identity (\ref{ramanujanidentity}) using Theorem \ref{equalitytheorem}.

\begin{thm} For all $n\in\mathbb{N}_{\geq 2}$, 
\[n=\displaystyle{\lim_{k\rightarrow\infty}} \sqrt{1 + (n-1)\sqrt{1 + n\sqrt{\ldots \sqrt{1+(n+k)}}}}.\]
\end{thm}

\begin{proof} We apply Theorem \ref{equalitytheorem} with the algebra $f:\mathbb{N}\times\mathbb{R}_{\geq 0}\rightarrow \mathbb{R}_{\geq 0}$ given by  $f(n,r) = \sqrt{1+(n+1)r}$ and the coalgebra $e:\mathbb{N}_{\geq 2}\rightarrow\mathbb{N}\times\mathbb{N}_{\geq 2}$ given by $e(n) = (n-2,n+1)$.  

For $n\in\mathbb{N}$, $f(n,-)$ is continuous, non-decreasing, and unbounded. 
We need a slight shift in indices to express the limit in terms of the enate map 
$e^\dag:\mathbb{N}_{\geq 2}\rightarrow \mathbb{R}^\omega_{\geq 0}$.  Using equation (\ref{concreteedag}) for $e^\dag$, we get

\[\begin{array}{rcl}
 e^\star n &=&
 \displaystyle{\lim_{k\rightarrow\infty}}\ (e^\dag(n))_k
        = \displaystyle{\lim_{k\rightarrow\infty}} \ (e^\dag(n))_{k+2}\\
        &&\\
        &=& \displaystyle{\lim_{k\rightarrow\infty}} \sqrt{1 + (n-1)\sqrt{1 + n\sqrt{\ldots \sqrt{1+(n+k)}}}}\\

     \end{array}\]

 $\mathbb{N}_{\geq 2}\subset\mathbb{R}_{\geq 0}$ and for $n\in\mathbb{N}_{\geq 2}$, $f(\val n,\nextt n) = \sqrt{1 + (n-2+1)(n+1)} = n$.  

For $c\in \mathbb{R}$ with $0<c<1$, 
\[ cf(n,r) = c\sqrt{1+(n+1)r} = \sqrt{c^2+c^2(n+1)r}\leq \sqrt{1+(n+1)(c^2r)} = f(n,c^2r).\]  
So we can use $m=2$.  

Next, observe that since $\val(n) = n-2$ and $\nextt n = n+1$, 
\[ \nextt^{j+1} n = n+j+1 \quad \mbox{ and }\val\nextt^{j} n = \val (n+j) = n+j-2.\]
So for $n\in \mathbb{N}_{\geq 2}$ and $0<c<1$, $f(\val\nextt^j n,0) = \sqrt{1 + ((\val\nextt^j n)+1)(0)} = 1\neq 0$, and 
\[\begin{array}{rcl}
\displaystyle{\lim_{j\rightarrow\infty}} c^{2^j}\frac{f(\val\nextt^{j} n,\nextt^{j+1} n)}{f(\val \nextt^{j} n,0)} &=& \displaystyle{\lim_{j\rightarrow\infty }} c^{2^j}\frac{f(n+j-2,n+j+1)}{f(n+j-2,0)}\\ \\
&=& \displaystyle{\lim_{j\rightarrow\infty}} c^{2^j}\frac{\sqrt{1+(n+j-2+1)(n+j+1)}}{ \sqrt{1+(n+j-2+1)(0)}}\\ \\
&=& \displaystyle{\lim_{j\rightarrow\infty}} c^{2^j}(n+j)\\
\\
&=& \displaystyle{\lim_{j\rightarrow\infty}} \frac{n+j}{(1/c)^{2^j}}\\ \\
&=& 0\\
\end{array}\]
by L'H\^ospital's rule.  

Thus, by Theorem \ref{equalitytheorem}, $e^\star n = n$ for all $n\in\mathbb{N}_{\geq 2}$. 
\end{proof}

In this way, we recover the Ramanujan identity

\begin{cor} $3 = \sqrt{1+2\sqrt{1+3\sqrt{1+4\sqrt{\ldots}}}}$.\end{cor}

And more generally,

\begin{cor} For $n\geq 2$, $n=\sqrt{1 + (n-1)\sqrt{1+n\sqrt{1+(n+1)\sqrt{1+\ldots}}}}$.
\end{cor}

Ramanujan used a more general version of this identity to obtain this result \cite{berndt1989ramanujans}, which states that for fixed $n$ and $a$, 

$$x+n+a = \sqrt{ax + (n+a)^2 + x\sqrt{a(x+n)+(n+a)^2 + (x+n)\sqrt{\ldots}}}.$$

We can use a similar approach to recover this equality for $x,n,a\in\mathbb{N}$ with $x\geq 1$ and $n+a\geq 1$, using $e:\mathbb{N}_{\geq n+a+1}\rightarrow\mathbb{N}\times\mathbb{N}_{\geq n+a+1}$ defined by $e(y) = (y-n-a-1,y+n)$ and $f:\mathbb{N}\times\mathbb{R}_{\geq 0}\rightarrow\mathbb{R}_{\geq 0}$ defined by  $f(z,r) = \sqrt{a(z+1)+(n+a)^2+(z+1)r}$. 

Consider $y = x+n+a$, $\val y = x-1$ and $\nextt y = x+n+a + n$, so $f(\val y,\nextt y) = \sqrt{a(x-1+1) + (n+a)^2 + (x-1+1)(x+2n+a)} = \sqrt{(x+n+a)^2} = x+n+a=y$.

In \cite{mitra2025generalization}, Mitra proves that this can be generalized 
 to the $n^{th}$ root.  For $n\geq 3$, 
\[\begin{array}{rcl}
x+1& =& \sqrt[n]{1+{n \choose 1}x+\ldots + {n\choose n-2} x^{n-2}+x^{n-1}\sqrt[n]{1+{n \choose 1}(x+n-1)}}\\
& & \overline{\overline{+\ldots + {n\choose n-2} (x+n-1)^{n-2}+(x+n-1)^{n-1}\sqrt[n]{\ldots}}}.\\
\end{array}\]
The notation above is intended to suggest that the two long square-root signs from the first line \emph{continue} to the second line.

We can also obtain the equality above for $x\in \mathbb{N}_{\geq 1}$ using Theorem \ref{equalitytheorem} with $e:\mathbb{N}_{\geq 2}\rightarrow\mathbb{N}\times\mathbb{N}_{\geq 2}$ defined by $e(y) = (y-2,y+n-1)$ and $f:\mathbb{N}\times\mathbb{R}_{\geq 0}\rightarrow\mathbb{R}_{\geq 0}$  
\[ f(z,r) = \sqrt[n]{1 + {n\choose 1}(z+1)+\ldots+{n\choose n-2}(z+1)^{n-2} + (z+1)^{n-1} r}.\]
We leave it to the reader to verify the remaining requirements of Theorem \ref{equalitytheorem} for these identities. 

\section{Nested Radical Expressions for Roots of Quadratics}\label{rootsofquadratics}

In this section, we consider the positive roots of quadratic equations of the form $$x^2-bx-a =0$$ where $a,b\in\mathbb{N}_{\geq 1}$.

These quadratics have two roots, $\frac{b\pm \sqrt{b^2+4a}}{2}$.  Since $a,b>0$, $b^2+4a> 0$, so both roots are real and since $a\geq 1$, $\frac{b-\sqrt{b^2+4a}}{2}<0<\frac{b+\sqrt{b^2+4a}}{2}$. 
The positive root is the unique non-negative $x$ which satisfies the expression \[x = \sqrt{a + bx}\]
By expanding, we expect to see   
\[ x = \sqrt{a + b\sqrt{a + b\sqrt{a+b\sqrt{\ldots}}}}\]
or equivalently, 
\[x = \sqrt{a + \sqrt{ab^2 + \sqrt{ab^6 + \sqrt{ab^{14}+\ldots}}}},\]
where each term is $ab^{2^{k+1}-2}$ for $k\in\mathbb{N}$.   

But as in Section \ref{ramanujan}, we need to be precise about what we mean by this infinite expression.  Again, we will view this as the limit  of the sequence $\sqrt{a+\sqrt{ab^2+\sqrt{\ldots+\sqrt{ab^{2^{k+1}-2}}}}}$ as $k\rightarrow\infty$.  We note that this is why we are currently restricting our attention to quadratics with only one positive root (since, if there were two positive roots, this limit could not be equal to both of them).  We will consider the case when there are two positive roots in Section~\ref{section-minus-2}.  So our goal in this section is to show that this sequence converges to the (unique) positive root.

 This section deals with the algebra $f\colon\mathbb{N}\times \mathbb{R}_{\geq 0} \rightarrow\mathbb{R}_{\geq 0}$ 
 given by $$f(n,r) = \sqrt{n+r}.$$  

Fix a quadratic of the form $x^2-bx-a$ with $a,b\in\mathbb{N}_{\geq 1}$ and let $x_0 = \frac{b+\sqrt{b^2+4a}}{2}$ be its positive root. 

Define \begin{equation}\label{quadcoalgcarrier}R = \{ b^{2^{k}-1}x_0: k\in\mathbb{N}\}\end{equation} and define $e:R\rightarrow\mathbb{N}\times R$ by \begin{equation}\label{quaddef}e(b^{2^k-1}x_0) = (ab^{2^{k+1}-2},b^{2^{k+1}-1}x_0).\end{equation}  Note that since $a,b\in \mathbb{N}_{\geq 1}$ and $k\in \mathbb{N}$, $ab^{2^{k+1}-2}\in\mathbb{N}$, so $e$ is a coalgebra for the functor $FX = \mathbb{N}\times X$.

For ease of notation, we will define $x_k = b^{2^k-1}x_0$. 

Using a quick induction, it is easy to verify for the coalgebra $(R,e)$, for $k\in\mathbb{N}$,

\begin{equation}\label{explicitquaddef}\begin{array}{rcccl}
\nextt^k x_0 &=& b^{2^{k}-1} x_0 &=& x_k\\
\val\nextt^{k} x_0 &=& \val x_{k}&=&  ab^{2^{k+1}-2}\\

\end{array}\end{equation}

Before we continue, again, to justify our use of an approximating corecursive algebra, we will show that $f:\mathbb{N}\times \mathbb{R}_{\geq 0}\rightarrow\mathbb{R}_{\geq 0}$ is not a corecursive algebra by showing that we can find a coalgebra $e:R\rightarrow\mathbb{N}\times R$ of the form described above such that the coalgebra-to-algebra morphisms from $e$ to $f$ are not unique. 

\begin{prop}\label{notCorecursive2} $f:\mathbb{N}\times \mathbb{R}_{\geq 0}\rightarrow\mathbb{R}_{\geq 0}$ defined by $f(n,r) = \sqrt{n+r}$ is not a corecursive algebra. \end{prop}

\begin{proof}

Fix a quadratic $x^2-bx-a=0$ with $a,b\in\mathbb{N}_{\geq 1}$, and suppose $b\geq 2$.  Define $R$ as in (\ref{quadcoalgcarrier}) and $e:R\rightarrow\mathbb{N}\times R$ as in (\ref{quaddef}).  
    Let $m\geq 1$ be a real number.  We will show that for each such $m$, we can define a coalgebra-to-algebra morphism from $e$ to $f$. 

    Define $g_m:R\rightarrow \mathbb{R}_{\geq 0}$ by 

    \[\begin{array}{rcl}
    g_m(x_0) &=& mx_0\\
    g_m(x_{k+1}) &=& (g_m(x_k))^2 - \val x_{k}\\
    \end{array}\]

    for $k\in\mathbb{N}$.  This is where we need the assumption that $b\geq 2$, since this guarantees that each $x_k$ is distinct, so $g_m$ is well defined.  Indeed, if we allow $b=1$, then $x_k=x_{k+1}$, so we must have $g_m(x_k)=g_m(x_{k+1})$.  Then since $\val x_k = ab^{2^{k+1}-2} = a$, this would mean that $g_m(x_k)$ is a (positive) root of $x^2-x-a = x^2-bx-a$, and thus, $g_m(x_k) = x_0$ for all $k$, and thus, $m=1$.  So since our goal is to define a family of such morphisms $g_m$ for all $m\geq 1$, we need to assume $b>1$. 

    To ensure that $g_m:R\rightarrow \mathbb{R}_{\geq 0}$, we can show by induction that $g_m(x_k) \geq x_k$, which is positive for all $k\in\mathbb{N}$. Note that since $x_0^2-bx_0-a=0$, $x_0^2-a=bx_0$.

    $g_m(x_0) = mx_0 \geq x_0 $.   If $g_m(x_k)\geq x_k$, then 
    
    \[\begin{array}{rcl}
    g_m(x_{k+1}) &=& (g_m(x_k))^2 - \val x_{k}\\
 &\geq& (x_k)^2 - \val x_k\\
 &=& (b^{2^k-1}x_0)^2 - ab^{2^{k+1}-2}\\
 &=& b^{2^{k+1}-2}x_0^2 - ab^{2^{k+1}-2}\\
 &=& b^{2^{k+1}-2}(x_0^2-a)\\
 &=& b^{2^{k+1}-2}(bx_0)\\
 &=& b^{2^{k+1}-1}x_0\\
 &=& x_{k+1}\\
    \end{array}\]

    as required. 

    To see that this is a coalgebra to algebra morphism, we need to check that $f\circ (\mathbb{N}\times g_m) \circ e(x_k) = g_m(x_k)$ for all $k\in\mathbb{N}$. 

    \[\begin{array}{rcl}
    f\circ(\mathbb{N}\times g_m)\circ e(x_k) &=& f(\val x_k,g_m(x_{k+1}))\\
    &=& \sqrt{\val x_k + (g_m(x_k))^2 - \val x_k}\\
    &=& g_m(x_k)\\

    \end{array}\]

Thus, since there are infinitely many coalgebra-to-algebra morphisms from $e$ to $f$, $f$ is not a corecursive algebra. 
\end{proof}

\begin{thm}\label{quadtheorem} 
Let $x_0$ be the positive root
of a quadratic polynomial of the form  $x^2-bx-a=0$, where $a$ and $b$ are positive natural numbers.
Then 
\[ x_0=\displaystyle{\lim_{k\rightarrow\infty}} \sqrt{a + \sqrt{ab^2 + \sqrt{\ldots \sqrt{ab^{2^{k+1}-2}}}}} .\]
\end{thm}

\begin{proof}
We use Theorem \ref{equalitytheorem} to obtain our result,
taking $f(n,r)=\sqrt{n+r}$.  For fixed $n\in\mathbb{N}$, $f(n,-)$ is continuous, non-decreasing, and unbounded.  We use $R$ and $e:R\rightarrow\mathbb{N}\times R$ defined in (\ref{quadcoalgcarrier}) and (\ref{quaddef}).  

We can express the limit in terms of the enate map 
$e^\dag:R\rightarrow \mathbb{R}^\omega_{\geq 0}$, using equations (\ref{concreteedag}) and (\ref{explicitquaddef}):

 \[\begin{array}{rcl}

     e^\star x_0 &=& 
     \displaystyle{\lim_{k\rightarrow\infty}}(e^\dag(x_0))_k
\\
     &=&\displaystyle{\lim_{k\rightarrow\infty}} \sqrt{\val x_0 + \sqrt{\val\nextt x_0+\sqrt{\val\nextt^2 x_0+\ldots + \sqrt{\val\nextt^{k}x_0 +0}}}}\\
     &=& \displaystyle{\lim_{k\rightarrow\infty}}\ \sqrt{a + \sqrt{ab^2 + \ldots + \sqrt{ab^{2^{k+1}-2}}}} \\
     \end{array}\]

We check that the remaining requirements of Theorem \ref{equalitytheorem} are satisfied.

$R\subset\mathbb{R}_{\geq 0}$, and for $x_k\in R$, 

\[\begin{array}{rcl}
f(\val x_k,\nextt x_k) &=& \sqrt{\val x_k+ x_{k+1}} \\
&=& \sqrt{ab^{2^{k+1}-2}+b^{2^{k+1}-1}x_0}\\

&=& b^{2^k-1}\sqrt{a+bx_0}\\
&=& b^{2^k-1}x_0\\
&=& x_k
\end{array}\]

since $x_0 = \sqrt{ a+ bx_0}$.  

     For $c\in\mathbb{R}$ with $0<c<1$, and $n\in\mathbb{N}$, $r\in \mathbb{R}_{\geq 0}$, 
     \[ c f(n,r) = c\sqrt{n+r} = \sqrt{c^2n + c^2r} \leq \sqrt{n+c^2r} = f(n,c^2r).\]     
Now we use Herschfeld's convergence idea.

Let $x\in R$, and note that $x=x_k = \nextt^k x_0$ for some $k\in\mathbb{N}$.  

$f(\val\nextt^j x,0) = f(\val\nextt^{j+k} x_0,0) = f(ab^{2^{j+k+1}-2},0) = \sqrt{ab^{2^{j+k+1}-2} + 0}\neq 0$, and for $0<c<1$, by (\ref{explicitquaddef}), 
     \[\begin{array}{rcl}
    \displaystyle{\lim_{j\rightarrow\infty}}c^{2^j}\frac{ f(\val\nextt^{j} x,\nextt^{j+1} x)}{f(\val\nextt^{j} x,0)}&=& \displaystyle{\lim_{j\rightarrow\infty}} c^{2^j}\frac{f(\val\nextt^{k+j} x_0,\nextt^{k+j+1} x_0)}{f(\val\nextt^{k+j} x_0,0)} \\
    &&\\
    &=&\displaystyle{\lim_{j\rightarrow\infty}}c^{2^j}\frac{\sqrt{a b^{2^{k+j+1}-2}+b^{2^{k+j+1}-1}x_0}}{\sqrt{a b^{2^{k+j+1}-2}+b^{2^{k+j+1}-1}(0)}}\\ \\
    &=&\displaystyle{\lim_{j\rightarrow\infty}} c^{2^j}\sqrt{ 1+ \frac{b}{a}x_0}\\ \\
    &=& 0\\
     \end{array}\]

     Hence, by Theorem \ref{equalitytheorem}, $e^\star x = x$ for all $x\in R$, so in particular, $e^\star x_0 = x_0$, as required.  
\end{proof}

So we can express positive roots of quadratics of the form $x^2-bx-a$ for $a,b\in \mathbb{N}_{\geq 1}$ as infinite nested radicals.  In particular, we have the following interesting examples. 

\begin{exa}
    $\phi=\frac{1+\sqrt{5}}{2}$, the Golden Ratio, satisfies $\phi^2-\phi-1=0$, so $$\phi = \sqrt{1 + \sqrt{1 + \sqrt{1 + \ldots}}}.$$
\end{exa}

\begin{exa}
\label{examples-iterated-constants}
For any $n,m \in\mathbb{N}_{\geq 1}$ with $n>m$, $n-m, nm\in\mathbb{N}_{\geq 1}$ and $n$ is the only positive root of $x^2-(n-m)x-nm=0$, so $$n = \sqrt{nm+\sqrt{(nm)(n-m)^2+ \sqrt{(nm)(n-m)^6+\sqrt{\ldots}}}}.$$

If $n\geq 2$ and $m=n-1$, then 
\[ n = \sqrt{n(n-1) + \sqrt{n(n-1) + \sqrt{n(n-1)+\ldots}}}.\]
For example, 
\[ 3 = \sqrt{6 + \sqrt{6 + \sqrt{6 + \ldots}}}.\]
More generally, for $a \in\mathbb{N}_{\geq 1}$,  $\sqrt{a + \sqrt{a + \cdots}} = \frac{1 + \sqrt{1 + 4a}}{2}$.
\end{exa}

\subsection{Quadratics with two positive roots}
\label{section-minus-2}

It is illuminating in this paper to contrast the work above with the situation concerning a quadratic with two positive roots.
We discuss this by way of an example, $x^2 -3x +2$.  In this case, we have $x = \sqrt{-2 + 3x}$. 
So our expression would seem to be
\[
x = \sqrt{-2 + 3\sqrt{-2 + 3\sqrt{-2 + 3 \cdots}}}.
\]
This is problematic for two reasons.
   First, the way we have defined things, the right side should be understood as the limit of a certain sequence of real numbers;
in this case it would be a sequence that starts $\sqrt{-2}$, $\sqrt{-2 +3\sqrt{-2}}$, etc.  Of course none of these are real numbers.  So all of the work
which we have done does not apply.  But we could ``fix'' things by considering an initial value $x_0$, and then considering the sequence $(x_n)$, where
\begin{equation}\label{eq-minus-2}
\begin{array}{lcl}
x_0 & &\mbox{is given} \\
x_{n+1} & = & \sqrt{-2 + 3 x_n}\\
\end{array}
\end{equation}
This brings us to the second problem: The limit depends on the value of $x_0$.

\begin{prop}\label{prop-two-roots}
Consider the sequence $(x_n)$ defined by (\ref{eq-minus-2}).
\begin{enumerate}
    \item
If $x_0 < 1$, then for some $n\geq 0$, $x_n < \frac{2}{3}$.  Then $x_{n+1}$ will be undefined, so that $(x_n)$ is not a sequence of real numbers. (If $x_0 < \frac{2}{3}$, then $x_1$ is undefined.)

\item
If $x_0 = 1$, or $x_0 =2$, then $(x_n)$ is a constant sequence.

\item
If $1 <x_0 < 2$, then $(x_n)$  is increasing, and $\lim x_n = 2$.

\item If $x_0 > 2$, then $(x_n)$ is decreasing, and $\lim x_n = 2$.
\end{enumerate}
\end{prop}

\begin{proof}
Let $f(x) = \sqrt{-2+3x}$. The derivative $f'(x)$ is positive, and so $f$ is strictly increasing on its domain.
Its fixed points are $1$ and $2$.

For $\frac{2}{3}\leq x< 1$, 
$f(x) - x <0$. So if $x_0<1$, the sequence  $(x_n)$ is decreasing as long as it is defined.
Assume towards a contradiction that the sequence is defined for all $n$.  Its limit is thus a number
$y$ such that $0\leq y < 1$.
By continuity, that limit satisfies $y = f(y)$.  
But the fixed points of $f$ are $1$ and $2$, meaning $y=1$ or $2$, and so this is our contradiction.

For $1 < x < 2$, $f(x) - x > 0$, that is, $f(x) > x$. So if $1<x_0<2$,  $(x_n)$ is increasing.
An induction on $n$ shows that 
if $1< x_0 < 2$, then $x_n < 2$ for all $n$.
Indeed, if $x_n < 2$, then $x_{n+1} = f(x_n) < f(2) = 2$. Once again, the sequence $(x_n)$ is bounded
and thus has a limit, and this limit must be a fixed point. Since $x_0 > 1$, the limit is  $2$.

Finally, we have the case $x_0 > 2$.  For $x>2$,  $f(x) - x <0$.
By induction, $x_{n} > x_{n+1} > 2$.
Hence $(x_n)$ is decreasing.  
Thus, it has a limit, and that limit is a fixed point of $f$.
  Since it must be at least $2$, it is in fact exactly $2$.
\end{proof}

We can also rephrase this discussion in terms of dynamical systems.
The fixed point $1$ is a repelling fixed point, since $f'(1) = 3/2 > 1$;
in contrast, $2$ is attracting since $f'(2) = 3/4 < 1$.

The example in this section also shows that there are cases where
we have an infinite nested expression with more than one reasonable interpretation, and 
the approximating corecursive algebra and its associated map $e^{\dag}$ gives a sequence whose limit depends on the initial value (which serves as the designated point in the definition of the approximating corecursive algebra).

\section{Nested radical expressions directly from corecursive algebras}\label{precisecorecursivealgebra}

We continue to study nested radical expressions.  
There have been many papers on such expressions; for example, Jones' book-length survey of this
topic~\cite{jones2025chronologycontinuedsquareroots}.
We are not interested in obtaining new results but rather in having something new to say about old results.
We consider expressions which might be treated
by methods which are a little simpler than what we saw for Ramanujan's expression (\ref{Ramanujan}).
We study these nested radicals in order to make 
connections to 
the ``top-down'' work suggested by corecursive algebras.  Prior work on this topic has been done by
Ratnayake, Annanthakrishna, and
Senadheera~\cite{RatnayakeEtAl}, and while our results appear to be different, their motivation is quite close to ours.

Our main result is stated in Theorem~\ref{theorem-Jay}. In this result, the function we need to define our nested radical is indeed itself a corecursive algebra, and thus, does not necessitate the use of Theorem \ref{equalitytheorem}.  We show that our desired algebra is a corecursive algebra by showing that it is isomorphic to another corecursive algebra.

However, in this section we will see another application of approximating corecursive algebras.  In order to recover a limit expression for $\pi$, we will need to look at the approximations of our two isomorphic corecursive algebras, and use the approximating corecursive algebra to show the equality required to calculate our limit.

We consider the functor 
$F\colon\Set\to \Set$ given by 
$FX = \set{-1,1} \times X$.  
We use $\eps$ as a variable ranging over $\set{-1,1}$.

\begin{lem}\label{abisomorphism}
The following $F$-algebras are isomorphic in $\Set$:
\begin{enumerate}
\item $([-1,1], a)$, where $a(\eps, x) = \frac{\eps}{2}(1+x)$.
\item $([-2,2],b)$, where $b(\eps, x) = \eps\sqrt{2 + x}$.
\end{enumerate}
The isomorphism is $i\colon [-2,2]\to [-1,1]$ given by 
\[
\begin{array}{rcl}
i(x)  & =  & \frac{2}{\pi} \arcsin \frac{x}{2}\\ \\
i^{-1}(x) & =  & 2 \sin(\frac{\pi}{2}x)\\
\end{array}
\]
\end{lem}

\begin{proof}
It is easy to see that $i$ and $i^{-1}$ as defined above are inverses.
We need only check that the diagram below commutes:
\[
\xymatrix@C+1pc{ \set{-1,1}\times  [-2,2] \ar[r]^-{b} \ar[d]_-{\set{-1,1}\times i} 
    &  [-2,2] \\ 
\set{-1,1}\times   [-1,1]  \ar[r]_-{a} &     [-1,1]   \ar[u]_-{i^{-1}}
   } 
\qquad
   \]

For $\eps \in \set{-1,1}$ and $x\in [-2,2]$,
\def\arraystretch{1.5}
\[
\begin{array}{lcll}
( i^{-1}\o a\o (\set{-1,1}\times i))(\eps,x) 
  & = &  ( i^{-1}\o a)(\eps, \frac{2}{\pi} \arcsin \frac{x}{2} ) \\
  & = & 
 i^{-1}(\frac{\eps}{2}(1 +  \frac{2}{\pi} \arcsin \frac{x}{2} ))\\
 & = &
 i^{-1}(\frac{\eps}{2} +  \frac{\eps}{\pi} \arcsin \frac{x}{2} )\\
  & = & 2\sin(\frac{\pi\eps}{4} + \frac{\eps}{2}\arcsin \frac{x}{2})\\
  &=& 2\varepsilon \sin(\frac{\pi}{4} + \frac{1}{2}\arcsin\frac{x}{2})\\
  &=& 2\varepsilon(\sin(\frac{\pi}{4})\cos(\frac{1}{2}\arcsin\frac{x}{2}) + \cos(\frac{\pi}{4})\sin(\frac{1}{2}\arcsin\frac{x}{2}))\\
   & = & 2\eps\frac{\sqrt{2}}{2} \biggl(\cos(\frac{1}{2}\arcsin \frac{x}{2}) + \sin(\frac{1}{2}\arcsin \frac{x}{2})
   \biggr) 
   \\
 & = & 
 \eps\sqrt{2}\sqrt{1 + \sin( \arcsin\frac{x}{2})} &\mbox{($*$)}\\  
 & = & \eps\sqrt{2 + 2(\frac{x}{2})} \\
  & = & \eps\sqrt{2 + x}\\
  & = & b(\eps, x)
\end{array}
\]
Here is an explanation of the line marked $(*)$.
Let $u = \frac{1}{2}\arcsin(\frac{x}{2})$.  Since $x\in [-2,2]$, $u\in [-\frac{\pi}{4},\frac{\pi}{4}]$.
For such $u$, $\sin u + \cos u \geq 0$, and then it follows that $\sin u + \cos u = \sqrt{1 + \sin(2u)}$.
\end{proof}

\begin{lem}
\label{lemma-corecursive-algebras}
The following $F$-algebras are corecursive: 
\begin{enumerate}
\item $([-1,1], a)$, where $a(\eps, x) = \frac{\eps}{2}(1+x)$.
\item $([-2,2],b)$, where $b(\eps, x) = \eps\sqrt{2 + x}$.
\end{enumerate}
\end{lem}

\begin{proof}
First, we will show that $([-1,1], a)$ is a corecursive algebra.   Let $X$ be a set, and let $e\colon X\to FX$.
As before, let $\val\colon X \to \set{-1,1}$ and $\nextt\colon X \to X$ 
be such that $e(x) = (\val x, \nextt x)$.
Consider the function set $[-1,1]^X$.  It carries a natural metric 
\[
d(f,g) = \sup_{x\in X} |f(x) - g(x)|.
\]
This metric is complete.  Consider also the endofunction $\Phi\colon [-1,1]^X\to [-1,1]^X$ 
given by $\Phi f = a \o Ff \o e$.  In more detail, for $x\in X$, 
\[ (\Phi f)(x) = a(\val x, f(\nextt x)) = \frac{\val x}{2}(1 + f(\nextt x)). \]
Let us check that $\Phi$ is a contracting map: $d(\Phi f, \Phi g) \leq \frac{1}{2} d(f,g)$.
\[\begin{array}{lcl}
d(\Phi f, \Phi g) & = & 
\displaystyle{\sup_{x\in X} }\displaystyle{\biggl|\frac{\val x}{2}(1 + f(\nextt x))} - \displaystyle{\frac{\val x}{2}(1 + g(\nextt x))}\biggr|\\ \\
 & = & \frac{1}{2} \displaystyle{\sup_{x\in X}} | f(\nextt x) - g(\nextt x) |\\ 
 \\
 & \leq & \frac{1}{2}\displaystyle{\sup_{x\in X}}|f(x) - g(x) | \\ \\
 & = & \frac{1}{2} d(f,g)
\end{array}
\]
$\Phi$ is a contraction.  By the Banach Contraction Mapping Theorem, it has a unique fixed point.  
A fixed point of $\Phi$ is exactly a coalgebra-to-algebra map from $e$ to $a$. 
 It follows that $([-1,1], a)$ is a corecursive algebra.   

Since the two $F$-algebras are isomorphic, it now follows that $([-2,2],b)$ is also a corecursive $F$-algebra.
\end{proof}

\begin{rem}
The isomorphism $i\colon [-2,2]\to [-1,1]$ is a bijection in $\Set$.  If we try to directly show that 
$([-2,2], b)$ is corecursive the same way, then the analogous function $\Phi$ would not be a contraction.
So our isomorphism is doing real work here.
\end{rem}

\begin{thm} 
For every  $(\eps_0, \eps_1, \ldots, \eps_n, \ldots)$ in $\set{-1,1}^\omega$, 
\[
\eps_0\sqrt{2 + \eps_1\sqrt{2 + \eps_2\sqrt{2 + \cdots }}}
 =  2\sin \biggl(\frac{\pi}{2} \biggl(\frac{\eps_0}{2} + \frac{\eps_0\eps_1}{4} + \frac{\eps_0 \eps_1\eps_2}{8} + \cdots\biggr)\biggr).
\]
\label{theorem-Jay}
\end{thm}

\begin{proof}

Let $E = \set{-1,1}^\omega$, the set of infinite sequences drawn from $\set{-1,1}$.  As in Example \ref{finalcoalgebraexample}, 
we have a final coalgebra structure $\pair{\head,\tail}= e: E\to F(E)$.

Since the algebras in Lemma~\ref{lemma-corecursive-algebras} are corecursive, 
there are unique functions $e^\dag\colon E \to [-1,1]$ and $e^\ddag\colon E \to [-2,2]$, 
so that the diagrams below commute:
\begin{equation}\label{twosquares}
\xymatrix@C+3pc{E \ar[r]^-{e} \ar[d]_-{e^\dag} 
    & \set{-1,1}\times E \ar[d]^-{\set{-1,1}\times e^\dag}\\ 
[-1,1]  & \ar[l]^-{a(\eps,x) =\frac{\eps}{2}(1+x)}  \set{-1,1} \times [-1,1]
   } 
\qquad\qquad
 \xymatrix@C+3pc{E \ar[r]^-{e} \ar[d]_-{e^\ddag} 
    & \set{-1,1}\times E \ar[d]^-{\set{-1,1}\times e^\ddag}\\ 
[-2,2]  & \ar[l]^-{b(\eps,x) = \eps\sqrt{2+x}}  \set{-1,1} \times [-2,2]
   }   
\end{equation}
Moreover, the uniqueness of solutions and the fact that $i^{-1}$ is an isomorphism of $F$-algebras tells us that 
\begin{equation}\label{key}
e^\ddag =i^{-1}\o e^\dag.
\end{equation}
Let us write these facts in a concrete way, starting with an element of $E$, say $s = (\eps_0, \eps_1, \ldots, \eps_n, \ldots)$.
The existence and uniqueness of $e^\dag$ tells us that there is a unique  $e^\dag(s) \in [-1,1]$
such that $e^\dag(s) = \frac{\eps_0}{2} (1 + e^\dag(\tail(s)))$. 
Thus, 
\begin{equation}\label{dag}
e^\dag(s) =  \frac{\eps_0}{2} (1 + \frac{\eps_1}{2} (1 + \frac{\eps_2}{2}(1 + \cdots ))) = 
\frac{\eps_0}{2} + \frac{\eps_0\eps_1}{4} + \frac{\eps_0 \eps_1\eps_2}{8} + \cdots
\end{equation}

For each $n$, \[e^\dag(s) = \displaystyle{\sum_{k=0}^n} \frac{\varepsilon_0\cdots\varepsilon_k}{2^{k+1}} + \frac{\eps_0\cdots\eps_n}{2^{n+1}}e^\dag(\tail^{n+1} s)\]

so we are justified in viewing $e^\dag(s)$ as the limit of the partial sums of (\ref{dag}).

We carry out the same steps on the square on the right in (\ref{twosquares}).
We see that 
\begin{equation}\label{ddag}
e^{\ddag}(s) = \eps_0\sqrt{2 + e^{\ddag}(\tail(s))} = 
\eps_0\sqrt{2 + \eps_1\sqrt{2 + \eps_2\sqrt{2 + \cdots }}}.
\end{equation}
So we can interpret this nested radical expression as $e^\ddag(s)$, which lies in $[-2,2]$.  

Now using (\ref{key}), we have $e^{\ddag}(s) =  i^{-1}( e^{\dag}(s)) =  2\sin (\frac{\pi}{2} e^\dag(s)) $.
In view of (\ref{dag}) and (\ref{ddag}), 
we have shown 

\[
\eps_0\sqrt{2 + \eps_1\sqrt{2 + \eps_2\sqrt{2 + \cdots }}}
 =  2\sin \biggl(\frac{\pi}{2} \biggl(\frac{\eps_0}{2} + \frac{\eps_0\eps_1}{4} + \frac{\eps_0 \eps_1\eps_2}{8} + \cdots\biggr)\biggr),
\]
as required.

\end{proof}

\begin{rem}
There is a long history of results like this, going back perhaps to the celebrated formula of Vi\`{e}te published in 1593.
Vi\`{e}te's product involves arbitrarily nested square roots.
Jones~\cite{jones2025chronologycontinuedsquareroots} 
cites Cipolla~\cite{Cipolla1908} for a result which would seem to be the finite version of Theorem~\ref{theorem-Jay}.
We are not aware of an earlier statement that exactly matches Theorem~\ref{theorem-Jay}, and certainly not of any
proofs that go via corecursive algebras.
\end{rem}

\subsection{A formula for $\mathrm{\pi}$ in nested radical form}\label{pisection}

This section studies an expression for $\pi$ which recalls 
the nested-radical form of Archimedes' polygon-doubling method; it is
closely related to Vi\`{e}te's product, which arises from the same radicals.
See~\cite{jones2025chronologycontinuedsquareroots} for a thorough history of nested radical expressions.
In order to obtain our desired limit, it will not be enough just to understand the relationship between $e^\dag(v)$ and $e^\ddag(v)$ for some appropriately chosen $v\in E$.  We will actually need to understand the relationship between sequences (whose limits turn out to be $e^\dag(v)$ and $e^\ddag(v)$, though we will not be using this fact). In order to do this, we will take advantage of the work in Section \ref{alphasection}.

First, by Theorem \ref{theorem-alpha-corecursive} and Lemma \ref{explicitalpha}, we can define 
\[ \alpha_a:\{-1,1\}\times [-1,1]^\omega\rightarrow[-1,1]^\omega
\qquad \mbox{ and } \qquad  \alpha_b:\{-1,1\}\times[-2,2]^\omega\rightarrow[-2,2]^\omega
\]
by
\[
\begin{array}{lcll}
\head \alpha_a(\varepsilon,s) & = & a(\varepsilon,-1)\\
\head\tail^k \alpha_a(\varepsilon,s)  & = & a(\varepsilon, \head \tail^{k-1} s) 
 &\mbox{for $k \geq 1$}
\\ \\
\head \alpha_b(\varepsilon,t)& = & b(\varepsilon,-2)\\
\head\tail^k \alpha_b(\varepsilon,t) & = & b(\varepsilon, \head \tail^{k-1} t)
 &\mbox{for $k \geq 1$}
\end{array}
\]

So defined, $\alpha_a$ and $\alpha_b$ are corecursive algebras. Furthermore, if we view $a$ and $b$ as pointed $F$-algebras with $-1$ and $-2$ as their respective designated points, by Proposition \ref{isomorphicACA} and Lemma \ref{abisomorphism}, $i^\omega:[-2,2]^\omega\rightarrow[-1,1]^\omega$ is an isomorphism of algebras from $\alpha_b$ to $\alpha_a$.

Thus, the following diagram commutes, where $\hat{e}^\dag$ and $\hat{e}^\ddag$ are the unique coalgebra-to-algebra morphisms.  Note that we use $\hat{e}^\dag$ and $\hat{e}^\ddag$ to avoid confusion with $e^\dag$ and $e^\ddag$ from earlier in this section.   Recall that $E = \{-1,1\}^\omega$ and $e = \langle\head,\tail\rangle$.

\[
      \begin{tikzcd}
        E \ar{d}[swap]{\hat{e}^\dag} \ar{r}{e} 
          \arrow[shiftarr={xshift=-60pt},swap,"\hat{e}^\ddag"]{dd}
      & 
        \{-1,1\}\times E \ar{d}{\{-1,1\}\times \hat{e}^\dag} 
          \arrow[shiftarr={xshift=80pt},"\set{-1,1}\times\hat{e}^\ddag"]{dd}
      \\
        \ [-1,1]^\omega 
        \ar{d}[swap]{(i^{-1})^\omega}
        &
      \{-1,1\}\times[-1,1]^\omega \ar{l}[swap]{\alpha_a}\ar{d}{\{-1,1\}\times (i^{-1})^\omega}
        \\
\ [-2,2]^\omega     
        & 
        \{-1,1\}\times[-2,2]^\omega \ar{l}{\alpha_b}
      \end{tikzcd}
\]

\begin{lem}\label{pilemma}
Define $t_0 =0 $ and $t_{k+1} = \sqrt{2+t_k}$. For $n\geq 3$,
\[ i^{-1}(2^{-n}) = \sqrt{2 - t_{n-1}}.\]
\end{lem}

\begin{proof}
Let $v=(1,-1,1,1,\ldots)\in E$.  So $v_1 = -1$, and the rest of the entries are $1$. 
Recall, $a(\varepsilon,-1) = 0= b(\varepsilon,-2)$.  
By Equation (\ref{concreteedag}), 
\[\begin{array}{rcl}
(\hat{e}^\dag(v))_{n} &=& a(v_0,a(v_1,\ldots,a(v_n,-1))) \\
&=& a(v_0,a(v_1,\ldots,a(v_{n-1},0)))\\
&=& a(1,a(-1,a(v_2,\ldots,a(v_{n-1},0))))\\
&=& \frac{1}{2}(1-\frac{1}{2}(1+a(v_2,\ldots,a(v_{n-1},0))))\\
&&\\
&=& \frac{1}{2}- \frac{1}{4} - \frac{1}{8} -\ldots - \frac{1}{2^n}\\
&&\\
&=& \frac{1}{2} - \frac{1}{4}\displaystyle{\sum_{k=0}^{n-2}} \frac{1}{2^k}\\
&&\\
&=& \frac{1}{2} -\frac{1}{4}(\frac{1-(\frac{1}{2})^{n-1}}{1-\frac{1}{2}})\\
&=& \frac{1}{2^n}\\
\end{array}\]

and

\[\begin{array}{rcl}
(\hat{e}^\ddag(v))_{n} &=& b(v_0,b(v_1,\ldots,b(v_n,-2))) \\
&=& b(v_0,b(v_1,\ldots,b(v_{n-1},0)))\\
&=& b(1,b(-1,b(v_2,\ldots,b(v_{n-1},0))))\\
&&\\
&=& \sqrt{2  -\sqrt{2 + b(v_2,\ldots,b(v_{n-1},0))}}\\
&&\\
&=& \sqrt{2 - t_{n-1}}\\
\end{array}\]

where in both calculations, we use the fact that $v_2=\ldots=v_{n-1}=1$.

Thus, since $(i^{-1})^\omega\circ \hat{e}^\dag = \hat{e}^\ddag$, we obtain our desired equation
\begin{equation}\label{pi-work-i-inverse}
i^{-1}(2^{-n}) = ((i^{-1})^\omega\circ \hat{e}^\dag(v))_{n} = (\hat{e}^\ddag(v))_{n} = \sqrt{2-t_{n-1}}.
\end{equation}

\end{proof}

\begin{prop} $\pi = \displaystyle{\lim_{n\rightarrow\infty}} 2^n\sqrt{2-\sqrt{2+\sqrt{2+\ldots+\sqrt{2}}}}$, where this expression has $n$ many radicals.\end{prop}

\begin{proof}  First observe that since $\displaystyle{\lim_{x\rightarrow 0} } \frac{\sin x}{x} = 1$, replacing $x$ with $2^{-n}\pi$ gives us $1=\displaystyle{\lim_{n\rightarrow\infty}} \frac{2^n\sin (2^{-n}\pi)}{\pi}$, so

\[\begin{array}{rcll}
\pi &=& \displaystyle{\lim_{n\rightarrow\infty}} 2^n \sin(2^{-n}\pi)\\
&=& \displaystyle{\lim_{n\rightarrow\infty}} 2^{n+1} \sin(2^{-(n+1)}\pi)\\
&=& \displaystyle{\lim_{n\rightarrow\infty}} 2^n (2\sin(\frac{\pi}{2} 2^{-n}))\\
&=&\displaystyle{\lim_{n\rightarrow\infty}} 2^n i^{-1}(2^{-n}) & \mbox{by definition of $i^{-1}$}\\
&=&\displaystyle{\lim_{n\rightarrow\infty}} 2^n \sqrt{2-t_{n-1}} & \mbox{by Lemma~\ref{pilemma}}\\
&=& \displaystyle{\lim_{n\rightarrow\infty}}2^n \sqrt{2 - \sqrt{2 + \sqrt{2 + \ldots + \sqrt{2}}}}\end{array}\]

and the final expression has $n$ many radicals, as required. 

\end{proof}

\section{Corecursive Algebras versus Final Coalgebras}\label{whycorecursivealgebras}

Often when trying to understand continuous objects through a coalgebraic lens, such as the unit interval \cite{freyd:real}, the Sierpi\'nski triangle \cite{BMRR}, and the Sierpi\'nski carpet \cite{NoquezMoss2026}, the object of interest is obtained as a final coalgebra. 
We did not use final coalgebras in this paper, and this section explains why.
The basic reason is that
corecursive algebras generalize final coalgebras (with the inverse structure), and they are much easier to find.
We argue that we \emph{could have} used
 final coalgebras for some of the results in this paper (and not for all of them), but to the best of our knowledge
 this usage is somewhat artificial.

In our examples which use an approximating corecursive algebra, we will next describe a method for finding a subalgebra which is a fixed point, and whose inverse is a final coalgebra.  We will see however that the most natural way to describe the carrier of this final coalgebra is as a subset of the corecursive algebra, so we do not gain any particular benefit from considering the final coalgebra instead of the corecursive algebra.   We will also see that in the case of the corecursive algebras in Section \ref{precisecorecursivealgebra},  it is impossible to use this method to find a corresponding final coalgebra.

\begin{lem}\label{twice} \cite[Lemma 7.2.7]{AMM25}
  Let $(A,\alpha)$ be a corecursive $H$-algebra,
  and let $(B,\beta)$ be a fixed point of $H$ which is a subalgebra
  via the monic $j\colon (B,\beta) \monoto (A,\alpha)$. 
  Suppose that for every
  coalgebra $e\colon X\to HX$, the unique solution
  $e^\dag\colon X \to A$ factors through $j$. Then
  $(B,\beta^{-1})$ is a final $H$-coalgebra.
\end{lem}

\begin{prop}\label{finalcoalgebra}
Assume that $f\colon \mathbb{N}\times \mathbb{R}_{\geq 0} \rightarrow\mathbb{R}_{\geq 0}$ has the following properties:
$f(-,0)$ is injective,
and for all $n\in\mathbb{N}$, $f(n,-):\mathbb{R}_{\geq 0}\rightarrow\mathbb{R}_{\geq 0}$ is injective.  Then $(\mathbb{R}^\omega_{\geq 0},\alpha)$ has a subalgebra $(B,\beta)$ such that 
$(B,\beta^{-1})$
is a final coalgebra.
\end{prop}

\begin{proof}
Recall from Example \ref{finalcoalgebraexample} that $\langle \head,\tail\rangle:\mathbb{N}^\omega\rightarrow\mathbb{N}\times\mathbb{N}^\omega$ is a final coalgebra  for the functor $FX = \mathbb{N}\times X$ (here we let the set be $\mathbb{N}$).  

Let $\langle\head,\tail\rangle^\dag:\mathbb{N}^\omega\rightarrow\mathbb{R}^\omega_{\geq 0}$ be the solution of $\langle\head,\tail\rangle$ in $\alpha$, so 
\[\langle\head,\tail\rangle^\dag = \alpha\circ (\mathbb{N}\times \langle\head,\tail\rangle^\dag)\circ \langle\head,\tail\rangle.\]  
Let $B = \langle\head,\tail\rangle^\dag[\mathbb{N}^\omega]$ be the image set of $\langle\head,\tail\rangle^\dag$.   Let $\beta = \alpha|_{\mathbb{N}\times B}$.  We  will show that 
$\beta$ maps into $B$ and hence regard $\beta$ as a map
$\beta:\mathbb{N}\times B\rightarrow B$.  For $(n,b)\in \mathbb{N}\times B$, $b = \langle \head,\tail\rangle^\dag(s)$ for some $s\in \mathbb{N}^\omega$.  
Let $t\in\mathbb{N}^\omega$ be such that $\head t = n$ and $\tail t = s$.  So 
\[\begin{array}{rcl}
\beta(n,b) &=& \alpha(n,b)\\
&=& \alpha(n,\langle\head,\tail\rangle^\dag(s))\\
&=& \alpha\circ (\mathbb{N}\times \langle \head,\tail\rangle^\dag)(n,s)\\
&=& \alpha\circ (\mathbb{N}\times \langle\head,\tail\rangle^\dag)\circ \langle\head,\tail\rangle(t)\\
&=&\langle\head,\tail\rangle^\dag(t)
\end{array}\]
Thus, $\beta(n,b)\in \langle\head,\tail\rangle^\dag[\mathbb{N}^\omega] = B$.  

$(B,\beta)$ is a subalgebra of $(\mathbb{R}^\omega_{\geq 0},\alpha)$, and $\langle\head,\tail\rangle^{\dag}$ factors through the inclusion $j\colon B\hookrightarrow \mathbb{R}^\omega_{\geq 0}$. Let $q:\mathbb{N}^\omega\rightarrow B$ be such that $\langle \head,\tail\rangle^\dag = j\circ q$.   So $\beta\circ (\mathbb{N}\times q)\circ \langle \head,\tail \rangle = q$. 

Next we will show that $(B,\beta)$ is a fixed point. Let $b\in B$ be given.  By the definition of $B$, there is $s\in \mathbb{N}^\omega$ such that $q(s) = b$.  Thus, 
\[\begin{array}{rcl}
b &=& q(s)\\
&=&\beta\circ (\mathbb{N}\times q)\circ \langle \head,\tail\rangle(s)\\
&=& \beta(\head s,q(\tail s))\\
\end{array}\]
Thus, $\beta$ is surjective. 

Now suppose $\beta(n,b) = \beta(m,c)$ for some $b,c\in B$.  Then $\alpha(n,b) = \alpha(m,c)$, so $\head\alpha(n,b) = \head\alpha(m,c)$,
and therefore $f(n,0) =f(m,0)$.  Thus, by the first condition in this proposition, $n=m$.  Then $\head\tail^{k+1} \alpha(n,b) = \head\tail^{k+1}\alpha(n,c)$, meaning $f(n,b_k)=f(n,c_k)$ by Lemma \ref{explicitalpha}.  So by the second condition, $b_k = c_k$.  Thus, $b=c$, so $\beta$ is injective. 

Hence $(B,\beta)$ is a fixed point. 

Now let $e:X\rightarrow\mathbb{N}\times X$ be given and let $e^\dag:X\rightarrow\mathbb{R}^\omega_{\geq 0}$ be its unique solution in $\alpha$.  Since $(\mathbb{N}^\omega, \langle\head,\tail\rangle)$ is a final coalgebra, there is a unique morphism $e^*:X\rightarrow\mathbb{N}^\omega$ such that $\langle\head,\tail\rangle\circ e^* = (\mathbb{N}\times e^*)\circ e$.  Thus, the following diagram commutes: 
    \[
      \begin{tikzcd}
        X \ar{d}[swap]{e^*} \ar{r}{e} 
      & 
        \mathbb{N}\times X \ar{d}{\mathbb{N}\times e^*} 
       \\
        \mathbb{N}^\omega 
        \ar{d}[swap]{q} \ar{r}{\langle\head,\tail\rangle}
        &
      \mathbb{N}\times\mathbb{N}^\omega  \ar{d}{\mathbb{N}\times q} 
        \\
        B \arrow[d,hook, swap, "j"]
        & 
        \mathbb{N}\times B \ar{l}{\beta} \arrow[d,hook,  "\mathbb{N}\times j"]\\
        \mathbb{R}^\omega_{\geq 0} & \mathbb{N}\times\mathbb{R}^\omega_{\geq 0} \ar{l}{\alpha}\\   
      \end{tikzcd}
\]
Hence, by the uniqueness of $e^\dag$, we must have $e^\dag = j\circ q \circ e^*$, so $e^\dag$ factors through $j$ as required.  

Thus, by Lemma \ref{twice}, $(B,\beta^{-1})$ is a final coalgebra.
\end{proof}

With this in mind, we examine the various corecursive algebras which appear in this paper. It may sometimes be possible to recover the same nested radical results through a final coalgebra rather than the proposed corecursive algebra, but observe that this requires restricting the domain in a somewhat unnatural way.  This may however simplify the later calculations, for example, we could replace $l$ as in Lemma \ref{limsuplemma} with the limit, rather than the $\limsup$, since it will only apply to sequences which are non-decreasing, but overall working with the corecursive algebra as in Theorem \ref{approximatecorecursivealgebra} is a more intuitive approach.

$f(n,r)= \sqrt{n+r}$ from Section \ref{rootsofquadratics} satisfies the requirements of Proposition \ref{finalcoalgebra}, so we could use Proposition \ref{finalcoalgebra} to obtain a final coalgebra.  However $f(n,r) = \sqrt{1+(n+1)r}$ from Section \ref{ramanujan} does not (since $f(n,0) = \sqrt{1+(n+1)0} = 1$ for all $n$, 
so $f(-, 0)$ is not injective).  In the latter case, we could change the designated point from $0$ to $1$.
The approximating algebra is 
\[
\alpha(n,(a_0,a_1,\ldots)) = \bigl(\sqrt{n+2},\ \sqrt{1+(n+1)a_0},\ \sqrt{1+(n+1)a_1},\ \ldots\bigr).
\]
The map $n\mapsto f(n,1)=\sqrt{n+2}$ is injective and each $f(n,-)$ is injective, so the
proof of Proposition~\ref{finalcoalgebra}, read with $y_0=1$ in place of $0$,
gives a subalgebra whose inverse is a final coalgebra.  The earlier results still hold
for this choice: $f(n,1)\geq 1$ gives monotonicity of $e^\dagger x$ (Lemma~\ref{lemma-mon}),
every solution $g$ of $e$ in $f$ satisfies $g\geq 1$ since $f\geq 1$.  The estimate in
Theorem~\ref{equalitytheorem} holds when we replace $f(\val\nextt^j x,0)$ with
$f(\val\nextt^j x,1)$.
However, we do not know if such an adjustment will always be possible for algebras $f$ satisfying the conditions in Theorem \ref{approximatecorecursivealgebra}. 

Now we turn our attention to the algebras $a$ and $b$ in Section \ref{precisecorecursivealgebra} for the functor $FX=\{-1,1\}\times X$.  These are not fixed points (neither is injective, since $a(1,-1) = a(-1,-1)$ and $b(1,-2) = b(-1,-2)$), and  we can show that there is no subalgebra of $a$ satisfying the requirements of Lemma \ref{twice}. Since $b$ is isomorphic to $a$, we will have the result for $b$ as well. 

 Recall that $a:\{-1,1\}\times[-1,1]\rightarrow[-1,1]$ is defined by $a(\varepsilon,x) = \frac{\varepsilon}{2}(1+x)$, and we showed in Lemma \ref{lemma-corecursive-algebras} that $([-1,1],a)$ is a corecursive algebra.

As in the proof of Theorem \ref{theorem-Jay}, let $E=\{-1,1\}^\omega$ and $e:E\rightarrow FE$ be the final coalgebra defined by $e=\langle\head,\tail\rangle$.  

As we saw in (\ref{dag}), for $s\in E$,

\[e^\dag(s) = \frac{\varepsilon_0}{2} + \frac{\varepsilon_0\varepsilon_1}{4} + \frac{\varepsilon_0\varepsilon_1\varepsilon_2}{8} + \ldots\]

\begin{lem}\label{binaryrep} 
The coalgebra-to-algebra map $e^\dag$ is surjective.
\end{lem}

\begin{proof}
For $s\in \{-1,1\}^\omega$,
\[\begin{array}{rcl}
e^\dag(s) &= & a\circ (\{-1,1\}\times e^\dag)\circ \langle\head,\tail\rangle (s)\\

&=&\frac{\head s}{2}(1 + e^\dag(\tail s) )
\end{array}\]
The map  $e^\dag$ is continuous for the product topology on $\{-1,1\}^\omega$, since streams agreeing on the first $n$ entries are mapped to numbers
within $2^{-n + 1}$ of each other.
The space of streams on a finite set is compact by Tychonoff's Theorem.
Therefore the image set $e^\dag[\{-1,1\}^\omega]$ is a compact set $X\subseteq [-1,1]$.
It satisfies $X = \frac{1}{2}(1+X) \cup \frac{-1}{2}(1+X)$.  Indeed, for $y\in X$, $y = e^\dag(s) = \frac{\head s}{2} (1 + e^\dag(\tail s)) \in \frac{1}{2}(1+X)\cup \frac{-1}{2}(1+X)$.  For $y\in \frac{1}{2}(1+X)\cup \frac{-1}{2}(1+X)$, assume without loss of generality $y\in \frac{1}{2}(1+X)$.  So $y = \frac{1}{2}(1 + e^\dag(t))$ for some $t\in \{-1,1\}^\omega$.  Let $s\in \{-1,1\}^\omega$ be such that $\head s = 1$ and $\tail s = t$.  Then $e^\dag(s) = \frac{\head s}{2}(1+e^\dag(\tail s)) = \frac{1}{2} (1+ e^\dag (t)) = y$, so $y\in X$.

By classic results of Hutchinson~\cite{Hutchinson81}, there is a unique non-empty compact set satisfying this equation. $[-1,1]$ is compact, and $\frac{1}{2}(1+[-1,1]) \cup \frac{-1}{2}(1+[-1,1]) = [0,1]\cup [-1,0] = [-1,1]$.  Thus,  the image set is exactly $[-1,1]$.
That is, 
\[e^\dag[\set{-1,1}^{\omega}] = [-1,1].
\]
\end{proof}

\begin{prop}
\label{prop-nosubalgebra}
Let $a\colon \set{-1,1} \times [-1,1]\to [-1,1]$ be $a(\eps, x) = \frac{\eps}{2}(1+x)$.
There is no subalgebra $(B,\beta)$ of $([-1,1],a)$ satisfying the conditions of Lemma \ref{twice}.
\end{prop}

\begin{proof}
    First note that $a$ is not injective, since $a(1,-1)=0=a(-1,-1)$.
    Suppose for contradiction that there is a subalgebra $(B,\beta)$ 
    where $\beta$ is an isomorphism, and 
    a monic algebra morphism $j:B\rightarrow [-1,1]$ from $\beta$ to $a$, such that for every coalgebra $h:X\rightarrow \{-1,1\}\times X$, the unique solution $h^\dag$ factors through $j$.  
In particular, $e^\dag$ (where $e:E\rightarrow \{-1,1\}\times E$ is defined by $\langle\head,\tail\rangle$) factors through $j$.  But $e^\dag$ is surjective
    by Lemma~\ref{binaryrep}, and thus
    so must be $j$.   But then $j$, being both injective and surjective, is an isomorphism (a bijection). 
    Every functor preserves isomorphisms, and thus $Fj$, too, is a bijection. 
    By hypothesis, $\beta$ is a bijection. But now $a = j\o \beta\o (Fj)^{-1}$ is a bijection.
But as we have seen, $a$ is not injective.  So we have a contradiction.
\end{proof}

The reason that Proposition~\ref{prop-nosubalgebra} is interesting is that Lemma \ref{twice} is the 
general condition
known to the authors at this time
for finding a final coalgebra from a corecursive algebra.  It has been used in several places in our work on 
continued fractions~\cite{mossnoquez2022corecursive}, for example.

So in this way, we see the necessity of working with corecursive algebras as opposed to final coalgebras.

\section{Perspective: Infinite Expressions}\label{infiniteexpressions}

Let $A$ and $M$ be sets, and fix $f\colon A\times M \to M$.\footnote{
To translate from our previous notation, $A$ here is $N$ and $M$ is $Y$.}
Consider an \emph{infinite expression} of the form
\begin{equation}
\label{f-eq}    
f(a_0, f(a_1, f(a_2, \ldots))),
\end{equation}
where $(a_n)$ is a sequence from $A$.
We want to raise in a very general way the issue of how to interpret these kinds of expressions in a given structure.

\begin{exa}
\begin{enumerate}
\item For the sum of an infinite geometric series, we fix a number $0\leq \gamma < 1$ and define 
$f\colon\reals_{\geq 0}\times \reals_{\geq 0}\to \reals_{\geq 0}$ by 
$f(n,r) = n + \gamma r$. So (\ref{f-eq}) is 
\[
a_0 + \gamma(a_1 + \gamma (a_2 + \cdots)).
\]
This series has a limit when $(a_n)$ is chosen from a bounded interval
$[0, K]$.
In this case, we want the infinite sum to equal $\sum_{i=0}^{\infty} \gamma^i a_i$.
But this is getting ahead of things, since we have not yet said anything about how (\ref{f-eq}) is to be interpreted.
    \item 
For the original Ramanujan expression, we take 
$f\colon\reals_{\geq 0}\times \reals_{\geq 0}\to \reals_{\geq 0}$, or even 
$f\colon\nat_{\geq 1}\times \reals_{\geq 0}\to \reals_{\geq 0}$.  We want $f(n,r) = \sqrt{1 + (n+1) r}$.
We also take $a_n = n+1$.  Then (\ref{f-eq}) becomes
\[
\sqrt{1 + 2\sqrt{1 + 3\sqrt{1 + 4\sqrt{\cdots}}}}
\]
\item We can vary things by taking 
$f\colon\nat_{\geq 1}\times \reals_{>0}\to \reals_{> 0}$.
And then we take 
$f(n, r) = n + \frac{1}{r}$.
With the same sequence $a_n$, we now get a continued fraction
\[
1 + \frac{1}{2 + \frac{1}{3 + \cdots }}.
\]

\end{enumerate}
\end{exa}

We study two ways to interpret (\ref{f-eq}): a \emph{limit-based} approach, and a \emph{fixed-point} approach.
In the limit-based approach we fix $a^*\in M$ and consider the sequence $(b_n)$ of approximants, where 
\begin{equation}\label{approximants}
b_n \;=\; f\bigl(a_0, f(a_1, \ldots f(a_n, a^*))\bigr), \qquad n \geq 0.
\end{equation}
We interpret (\ref{f-eq}) as $\lim_n b_n$. This sequence $(b_n)$ is the sequence 
$\langle\head,\tail\rangle^\dag(a)$ (the enate map of $\langle\head,\tail\rangle$) where $a=(a_0,a_1,\ldots)$,  for the coalgebra $\langle\head,\tail\rangle:A^\omega\rightarrow A\times A^\omega$ and the approximating corecursive algebra obtained from the pointed algebra $f:1+A\times M\rightarrow M$, whose designated point is 
the given $a^*\in M$.

In the fixed-point approach we introduce variables  $x_0$, $x_1$, $\ldots$, and then we aim to solve
an \emph{infinite system of equations} 
\begin{equation}\label{aim}
\begin{array}{lcl}

x_{n} & = & f(a_{n}, x_{n+1})\\ 
 \end{array}
\end{equation}

We raise the issue of comparing the two approaches.
The limit-based approach is more natural from everyday mathematics, especially continuous mathematics, and the fixed-point 
approach seems natural to those familiar with algebraic methods coming from the semantic side of computer science.
We ask:
\begin{enumerate}
    \item 
What are some general conditions under which the limit-based approach and the fixed-point approach agree?
\item Are there interesting examples where one approach succeeds and the other fails? 
\item What about the dependence of the limit approach on $a^*$?
\item Clearly, we need to take into account the growth rate of the input sequences $(a_n)$ in both approaches.
Are there other important restrictions that one needs to consider in this work?
\end{enumerate}

We close with a sample result of the kind we are after.

\begin{prop}\label{after}
Assume that $M$ carries the structure of a complete metric space of finite diameter, 
so that $M^{\omega}$ is also a complete metric space in the supremum norm. 
Let $(a_n)$ be any sequence of elements of $A$.    Assume that there is some $\lambda < 1$ such that for all $n\in \nat$ and all $x,y\in M$, 
\[
d(f(a_n,x), f(a_n, y)) \leq \lambda d(x,y).
\]
Then the system (\ref{aim}) has a unique solution $(b^*_n)$.
Moreover, for every choice of $a^*\in M$, the sequence $(b_n)$ from (\ref{approximants}) converges to $b^*_0$.  Therefore, in this setting 
the limit-based approach
and the fixed-point approach agree.  
\end{prop}

\begin{proof}
Define \[
\phi\colon M^{\omega} \to M^{\omega} \qquad\qquad \phi((b_n)) =(f(a_n, b_{n+1}))
\]
We check that $\phi$ is a contraction.  Fix sequences $b = (b_n)$ and $c = (c_n)$.
\[
d(\phi(b),\phi(c))=\sup_n d\bigl(f(a_n,b_{n+1}),f(a_n,c_{n+1})\bigr)
\leq \lambda\sup_n d(b_{n+1},c_{n+1})\leq\lambda\, d(b,c).
\]
By Banach's Contraction Mapping Theorem, $\phi$ has a unique fixed point, call it $b^* = (b^*_n)$.
Being a fixed point, we have that for all $n$, $f(a_n, b^*_{n+1}) = b^*_{n}$.
So $(b^*_n)$ is a solution to (\ref{aim}).

Let $c$ be the constant sequence $(a^*)$. 
The proof of Banach's Contraction Mapping
Theorem shows that iterating $\phi$ from any starting point converges to the fixed
point; in particular, $d(\phi^n(c), b^*)\to 0$.  Convergence in $M^\omega$ implies
convergence of the first terms in $M$.
By induction on $n$, we have that for all $k$,
\[ (\phi^{n}(c))_k = f(a_k, f(a_{k+1},\ldots ,f(a_{k+n-1},a^*))).\]
Taking $k = 0$ shows that for all $n\geq 1$, $(\phi^{n}(c))_0 = b_{n-1}$.
The first term of $\phi^n(b^*)= b^*$ is $b^*_0$.
So we see that $\lim_n d(b^*_0, b_n) = 0$.  That is, $\lim b_n  = b^*_0$ in $M$. 
\end{proof}

\begin{rem}
Proposition~\ref{after} was inspired by our work on the algebra $a$ in Section~\ref{precisecorecursivealgebra}.
The functor was
$FX = \set{-1,1} \times X$, and the algebra was 
$([-1,1], a)$ given by $a(\eps, x) = \frac{\eps}{2}(1+x)$.
We showed that this algebra was corecursive, and the argument was essentially the same as that of Proposition~\ref{after}.  
However, we would not be able to directly use Proposition~\ref{after} in connection 
with the algebra $b$ in the same section: this is where the isomorphism in that section came in handy.

Furthermore, Proposition~\ref{after} does not cover
the Ramanujan iterated root identity
and the work on quadratics.
This is because in both cases, $M=\mathbb{R}_{\geq 0}$ is unbounded and
$f(n,-)$ is not a contraction.
For those,
Theorem~\ref{approximatecorecursivealgebra} takes over: the limit-based value, when a solution exists, is the
least solution of the system.

Finally, the independence of the limit from $a^*$  is part of Proposition~\ref{after}.
The work in Section~\ref{section-minus-2} on quadratics with two positive roots shows that in general the limit-based approach is not uniquely defined;
the limit does depend on the starting value, as we saw in Proposition~\ref{prop-two-roots}.  The reason we cannot apply Proposition~\ref{after} is that the metric space does not have finite diameter and the function $f$ is not a contraction.
\end{rem}

\section{Conclusion}\label{conclusion}

Our main result is that, for a nested expression given by an algebra
$f\colon\mathbb{N}\times\mathbb{R}_{\geq0}\to\mathbb{R}_{\geq0}$ which is
continuous, non-decreasing and unbounded in the second variable, and coalgebra $e:X\rightarrow\mathbb{N}\times X$ with enate map $e^\dag:X\rightarrow\mathbb{R}^\omega_{\geq 0}$, the bottom-up limit
$l\o e^\dag$ always exists as an element of $\overline{\mathbb{R}}_{\geq 0}$, and 
whenever the system of equations has any solution in $f$, $l\circ e^\dag$
gives rise to a solution $\estar$, and it 
is  the \emph{least} one (Theorem~\ref{approximatecorecursivealgebra}).
If $f$ is corecursive, $\estar$ is the unique solution; under the further hypotheses of
Theorem~\ref{equalitytheorem}, $\estar$ equals the intended value, as for Ramanujan's identity
and the roots of quadratics.

This paper is part of a larger program relating coalgebra,
 a field with a lot to say about infinite processes, to continuous mathematics.
 Other topics in this larger program include
presentations of the unit interval and of fractal sets such as the Sierpi\'nski triangle
and carpet as final coalgebras or corecursive algebras, and the connection to
continued fractions. 
We have not proved new identities.
Instead, we unified a number of results on iterated roots and similar matters.
The point again is to connect the discussion of
such expressions with coalgebra. 
 The notion of an approximating corecursive algebra is new;
it sometimes succeeds where corecursive algebras fail, just as corecursive algebras
sometimes succeed where final coalgebras fail.

\paragraph{Algebras studied}
\begin{enumerate}
  \item \emph{Corecursive.} For $f$ as above, the approximating algebra
  $\alpha$ on $\mathbb{R}_{\geq 0}^\omega$ is corecursive, whether or not $f$ is.
  On $\{-1,1\}\times[-1,1]$ and $\{-1,1\}\times[-2,2]$ we have the corecursive algebras $a$ and $b$
  from Lemma~\ref{abisomorphism}
together with their approximating algebras $\alpha_a,\alpha_b$.
  \item \emph{Not corecursive.} $f(n,r)=\sqrt{1+(n+1)r}$ (Example~\ref{notCorecursive1})
  and $f(n,r)=\sqrt{n+r}$ (Proposition~\ref{notCorecursive2}).
\end{enumerate}
$a$ and $b$ appear in \cite{RatnayakeEtAl}, and all the rest  of these are new here.

\paragraph{Next steps}
We note that our work on approximating corecursive algebras requires that the original algebra $f:\mathbb{N}\times \mathbb{R}_{\geq 0}\rightarrow\mathbb{R}_{\geq 0}$ be non-decreasing in the second variable.  It is unknown if this construction can be adapted to a situation where $f$ is non-increasing in the second variable.  This would be useful for understanding continued fractions, which we have mentioned in multiple places throughout this paper as a motivating example. In \cite{mossnoquez2022corecursive}, we use the corecursive algebra $\alpha:\mathbb{N}\times \mathbb{R}_{\geq 0}\rightarrow\mathbb{R}_{\geq 0}$ defined by $\alpha(n,r) = n + \frac{1}{1+r}$ to prove things about continued fractions.  We wonder if there is a way to adapt our work here to allow us to define an approximating corecursive algebra from this algebra. 

As we saw with our list of questions in Section \ref{infiniteexpressions}, our discussion of final coalgebras in Section \ref{whycorecursivealgebras}, and our discussion of the two positive roots case in Section \ref{section-minus-2} (where there may be a connection to dynamical systems), there are many directions one could take towards generalizing this work.

\bibliographystyle{alphaurl}
\bibliography{refs}

\end{document}